\documentclass[12pt,onecolumn]{IEEEtran}
\usepackage{amsmath,amssymb,amsthm}
\usepackage{bbm,bm}
\usepackage{graphicx}
\usepackage[dvipsnames]{xcolor}
\usepackage{cite}
\usepackage{hyperref}
\hypersetup{
    colorlinks=true,
    linkcolor=BrickRed,
    citecolor=blue,
    urlcolor=NavyBlue
}
\newtheorem{theorem}{Theorem}
\newtheorem{lemma}{Lemma}
\newtheorem{proposition}{Proposition}
\theoremstyle{definition}
\newtheorem{remark}{Remark}
\newcommand{\Prb}{\mathbbmss{P}}
\newcommand{\E}{\mathbbmss{E}}
\newcommand{\CN}{\mathcal{N}_{\mathbb{C}}}
\newcommand{\imag}{\mathrm{i}}
\renewcommand{\Re}{\operatorname{Re}}
\renewcommand{\Im}{\operatorname{Im}}
\begin{document}
\title{Superposition Signaling for Integrated Sensing and Communication}
\author{
    Gökhan~Yılmaz,
    Hamdi~Joudeh
    and~Giuseppe~Caire
    \thanks{
        This paper was presented in part at the Asilomar Conference on Signals, Systems, and Computers, Pacific Grove, CA, USA, 2026 \cite{Yilmaz2026c}.
    }%
    \thanks{
        Gökhan Yılmaz and Hamdi Joudeh are with the Department of Electrical Engineering, Eindhoven University of Technology, 5600 MB Eindhoven, Netherlands (e-mail: \texttt{g.yilmaz@tue.nl}; \texttt{h.joudeh@tue.nl}). 
        Giuseppe Caire is with the Faculty of Electrical Engineering and Computer Science, Technical University of Berlin, 10623 Berlin, Germany (e-mail: \texttt{caire@tu-berlin.de}).
    }%
    \thanks{
        This work was supported by the European Research Council (ERC) under Grant 101116550.
        The work of Giuseppe Caire was supported by the Gottfried Wilhelm Leibniz-Preis 2021 of the German Science Foundation (DFG).
    }%
}
\maketitle
\begin{abstract}
We study the capacity of an integrated sensing and communication system operating with orthogonal frequency division multiplexing, where the integrated sidelobe level of the transmit signal is adopted as a sensing cost.
The problem reduces to the capacity of a complex additive white Gaussian noise channel under second-moment and kurtosis constraints.
The sensing- and communication-optimal endpoints are attained by circularly symmetric constant-modulus and complex Gaussian inputs, respectively; while in between, the capacity-achieving input distribution is supported on finitely many concentric rings.
We propose the superposition of the two endpoint inputs as a simple signaling scheme, tunable through a single power-allocation parameter; and whose rate admits a tractable exact expression.
We show that the worst-case gap between the capacity and the superposition rate, over all signal-to-noise ratios and sensing budgets, equals the largest gap between the constant-modulus capacity and its maximum-entropy upper bound.
We further show that this gap is no more than $0.043$ bits per signaling dimension.
\end{abstract}

\section{Introduction}
\label{sec:intro}
The integration of sensing and communication functionalities into a single wireless system, known as integrated sensing and communication (ISAC), is envisioned as a core feature of next-generation wireless networks \cite{3GPP22137}.
This prospect has prompted a large body of work on the theoretical performance limits \cite{Ahmadipour2025} and waveform design \cite{FLiu2025b} of ISAC systems.
In particular, information-theoretic studies have characterized the performance limits under various sensing criteria, such as state estimation distortion \cite{Kobayashi2018, Kobayashi2019, Ahmadipour2023, Ahmadipour2024, Joudeh2024}, detection error exponents \cite{Joudeh2022, Chang2023, Joudeh2023, Wu2024, Yilmaz2026b}, and parameter estimation error \cite{Xiong2023, Seo2024, Yilmaz2026a}.
A common theme in these studies is a fundamental trade-off between communication and sensing performance, which arises since both functionalities rely on a shared waveform that must balance their often conflicting requirements.
An instance of this trade-off, referred to as the \emph{deterministic-random trade-off} in \cite{Xiong2023}, emerges in the choice of the input distribution when Gaussian inputs, which are optimal for communication alone, fail to attain all Pareto-optimal points, as points that favor sensing require ``less random'' inputs.

In this work, we study such a trade-off in a monostatic ISAC system operating with orthogonal frequency division multiplexing (OFDM) where the normalized integrated sidelobe level (ISL), a classical performance metric in radar \cite{Golay1977, Stoica2009}, is adopted as the sensing cost.
Under a common low-mobility assumption, the normalized ISL in OFDM boils down to the empirical variance of the input power across a transmission block relative to its squared mean (see Section \ref{subsec:power_and_ISL}).
Hence, it depends only on the empirical second and fourth moments of the input, which leads to a single-letter capacity formulation.
Specifically, for the complex additive white Gaussian noise (AWGN) channel $Y = X + Z$ with $Z \sim \CN(0,\sigma^2)$, we show that the capacity under a power budget $P$ and a normalized ISL budget $S$ is given by
\begin{equation}
\label{eq:capacity}
\begin{aligned}
    C(P,S) = \ \sup_{F_X} \ I(X&;Y) \\
    \mathrm{s.t.} \ \ \E[|X|^2] &\leq P \\
    \kappa_X - 1 &\leq S
\end{aligned}
\end{equation}
where $\kappa_X \triangleq \E[|X|^4]/(\E[|X|^2])^2$ is the kurtosis of the single-letter input random variable $X$.

For any fixed $P$, the capacity $C(P,S)$ in \eqref{eq:capacity} has two endpoints of interest.
The first is the communication-optimal endpoint occurring at $S = 1$, the smallest ISL budget for which the kurtosis constraint is inactive; and where capacity is attained by the Gaussian input $X_{\mathrm{G}} \sim \CN(0,P)$.
The second is the sensing-optimal endpoint, where the ISL budget takes its minimum value $S = 0$, and capacity is attained by the constant-modulus input $X_{\mathrm{CM}} \triangleq \sqrt{P}\, e^{\imag \Theta}$ with uniform phase $\Theta \sim \mathcal{U}[-\pi,\pi)$.
In between these two extremes, it can be shown that the capacity-achieving input has uniform phase and discrete amplitude (see Section \ref{subsec:intermediate_regime}).

Nevertheless, despite the known structure, neither the capacity nor the capacity-achieving input is available in closed form in general; and their evaluation requires a numerical search.
This motivates us to study a simple and tractable signaling scheme that strikes a tunable balance between the communication and sensing functionalities.
To this end, we propose the superposition of the two endpoint inputs
\begin{equation}
    X_{\lambda} \triangleq \sqrt{1-\lambda} \, X_{\mathrm{G}} + \sqrt{\lambda} \, X_{\mathrm{CM}} \label{eq:superposition}
\end{equation}
where $X_{\mathrm{G}}$ and $X_{\mathrm{CM}} $ are independent, and $\lambda = \sqrt{1-S}$ is chosen as the value that maximizes the rate under the ISL budget $S$.
Unlike the capacity in \eqref{eq:capacity}, the rate achieved by $X_{\lambda}$ admits an exact expression.
Moreover, the superposition scheme lends itself to simple implementation by superposing codewords from two independent codebooks, and using joint or successive decoding at the receiver.

Our main goal in this work is to understand how the rate achieved by superposition signaling compares to the capacity. 
In our main result, we show that the gap between the two is uniformly small, at most approximately $0.043$ bits over all signal-to-noise ratios (SNRs) and ISL budgets.

\subsection{Related work}
\subsubsection*{OFDM and ISL}
Our choice to focus on OFDM transmission and the normalized ISL metric for sensing is motivated by both practical relevance and analytical tractability.
OFDM is the backbone of current wireless standards and is expected to remain central in future networks \cite{3GPP38765}.
It naturally combines communication with delay-Doppler recovery, as initially demonstrated by Sturm and Wiesbeck \cite{Sturm2011} back in 2011; and it has now become one of the most widely considered waveforms for ISAC \cite{FLiu2025b}, with favorable sensing properties in low-mobility scenarios in terms of the ranging (i.e., delay estimation) Cramér--Rao bound (CRB) \cite{FLiu2026}, the autocorrelation function \cite{FLiu2025}, and the ambiguity function \cite{Zhang2025}.

As for the ISL metric, it naturally arises from the ambiguity function \cite{Woodward1953}, a classical tool in radar that describes the matched-filter response of the sensor to a single target over the delay-Doppler grid.
The ambiguity function peaks at the bin containing the target, i.e., the main lobe. Having large values at the remaining bins, i.e., the \emph{sidelobes}, degrades the ability of the sensor to correctly identify the truly occupied bins, especially in noisy scenarios or when detecting weak targets in the presence of strong ones \cite{Rihaczek1965}.
Taking the total sidelobe power of the ambiguity function yields the ISL, which is commonly normalized by the main-lobe power so that it does not scale with the transmit power \cite{Zhang2025}
(the normalized ISL is also known as the integrated sidelobe ratio (ISLR) \cite[Sec.~2.8]{Cumming2005}).
Its reciprocal is the merit factor of Golay \cite{Golay1977}, a long-standing criterion for designing low-sidelobe sequences \cite{Stoica2009, Aubry2013, Song2015}.
Beyond being a design criterion, the ISL characterizes a lower bound on the on-grid ranging error exponent \cite{Yilmaz2026b}, and the detection probability of the cell-averaging constant false alarm rate (CA-CFAR) detector \cite{Geiger2026}.

As an alternative, a more stringent ambiguity-function-based metric is the peak sidelobe level (PSL) \cite{Golay1977}.
However, unlike the ISL, the PSL is far less tractable and, e.g., does not reduce to a moment constraint as in \eqref{eq:capacity}.
For ranging, the resulting problem under a PSL constraint has recently been studied in \cite{Zhao2026}, albeit only in the high-SNR regime.
\subsubsection*{Kurtosis constraints beyond ISAC}
Constraints on the kurtosis (or the fourth moment) of the input are encountered in other settings as well.
Since the kurtosis measures the \emph{peakedness} of a distribution \cite{Lozano2012}, it has been used in wireless communications to rule out peaky signaling.
Specifically, Médard and Gallager \cite{Medard2002} used it to model spread-spectrum signaling over wideband fading channels, whereas Gursoy \emph{et al.} \cite{Gursoy2005} and Bhaskaran and Telatar \cite{Bhaskaran2006}, motivated by peak-to-average power ratio requirements, adopted it to limit bursty transmissions over non-coherent Rician and Rayleigh fading channels, respectively.
In optical fiber channels, the nonlinear interference has been shown to grow with higher-order moments of the input, including the fourth moment \cite{Dar2014, Fehenberger2016}, which has motivated kurtosis-limited constellation shaping \cite{Gultekin2022}.
Hence, the formulation in \eqref{eq:capacity} is of interest beyond the ISAC setting considered here.
\subsubsection*{Constellation shaping for ISAC}
Within ISAC, problems closely related to \eqref{eq:capacity} have been considered in the constellation-shaping literature.
Du \emph{et al.} \cite{Du2024} showed that the variance of the ambiguity function sidelobes in OFDM grows with the fourth moment of i.i.d.\ inputs.
To control the sidelobes, they further proposed probabilistic shaping of quadrature amplitude modulation (QAM) constellations to maximize the rate under a fourth-moment constraint, via a modified Blahut--Arimoto algorithm.
Geiger \emph{et al.} \cite{Geiger2026} studied autoencoder-based geometric, probabilistic, and joint shaping under a kurtosis constraint, including practical schemes based on probabilistic amplitude shaping.
While these works evaluate the sensing cost in expectation over i.i.d.\ inputs, type-based shaping with worst-case sensing guarantees has recently been considered in \cite{Jing2026}; drawing on the use of constant-composition codes in ISAC in earlier works \cite{Joudeh2022, Wu2024}.

\subsection{Overview and contribution}
We now give an overview of the rest of the paper, and our main technical contributions.
In Section~\ref{sec:setting}, we provide a detailed description of the considered OFDM--ISAC setting; and we further show that, under power and normalized ISL constraints, the capacity admits the formulation in \eqref{eq:capacity}.
In Section~\ref{sec:optimal}, we characterize the capacity-achieving input distribution.
As highlighted earlier, the capacity is attained by a constant-modulus input with uniform phase at $S=0$, and by a complex Gaussian input at $S=1$.
In between the endpoints, i.e., $0 < S < 1$, the optimal input consists of finitely many concentric rings, which we show by adapting the analysis of Gursoy \emph{et al.} \cite{Gursoy2005} for the non-coherent Rician fading channel.

In Section~\ref{sec:bounds}, we study capacity upper and lower bounds based on the maximum output and input entropies, respectively, subject to moment constraints \cite{Geiger2026}, and present them in new equivalent forms. The new form of the upper bound decomposes in the same way as the superposition rate, which is instrumental to our main result.
We then study the proposed superposition scheme in Section~\ref{sec:superposition}.
The proposed scheme has a single design parameter, set by the ISL budget alone; and its rate admits a simple, exact expression as the sum of constant-modulus and Gaussian capacities at their respective SNRs.
Our main result shows that the worst-case gap between capacity and the superposition rate over all SNRs and ISL budgets reduces to the supremum of a function of the SNR alone.
Interestingly, this function turns out to be the difference between the maximum-entropy capacity upper bound at the sensing-optimal endpoint $S=0$ and the constant-modulus capacity, which we refer to as the \emph{slack}.
We further show that its supremum is attained within an explicit bounded interval, yielding a worst-case gap of approximately $0.043$ bits.

Finally, we prove our main result in Section~\ref{sec:proof}.
There, we show that the capacity upper bound decomposes into a Gaussian term and a constant-modulus term, mirroring the superposition lower bound.
As the Gaussian terms coincide, the gap is upper-bounded by the slack at a reduced SNR, and we show that this bound is tight at high SNR.
To restrict the evaluation of the supremum of the slack to a bounded interval, we derive two monotonic upper bounds on it, vanishing at low and high SNR, respectively.

\subsubsection*{Notation}
We adopt basic notation, which is mostly clear from the context.
$F_X(x)$ and $f_X(x)$ denote the cumulative distribution function (cdf) and the probability density function (pdf) of a random variable $X$, respectively.
$\CN(\mu,\sigma^2)$ denotes the proper complex Gaussian distribution with mean $\mu$ and variance $\sigma^2$, and $\mathcal{U}[a,b)$ denotes the uniform distribution on $[a,b)$.
$\log(\cdot)$ denotes the natural logarithm, so that information quantities are in nats, whereas the figures plot rates in bits.

\section{Problem Setting}
\label{sec:setting}
As discussed in the introduction, the core problem we consider is the capacity of the complex AWGN channel under second-moment and kurtosis constraints.
In this section, we describe how it arises in a monostatic OFDM--ISAC setup, where a transmitter conveys a message to a remote receiver, while a co-located sensor uses the backscattered signals to recover the delay-Doppler parameters of potential targets on a grid.
We first introduce the signal model, then express the ISL of a codeword through its empirical moments, and finally define the capacity of the resulting cost-constrained channel.

Note that the on-grid model we adopt is a common idealization in radar, which leads to a clean formulation of the sensing cost \cite{Sturm2011, Zhang2025, Yilmaz2026b}.
Moreover, as the bandwidth and the measurement time grow, which is in line with our asymptotic analysis (see Remark~\ref{remark:asymptotic}), the delay-Doppler resolution improves, and the quantization error incurred by the on-grid model is expected to become negligible.

\subsection{Signal model}
The considered OFDM--ISAC system employs $K$ subcarriers, and each transmission spans $N$ OFDM symbols.
A transmission block (or a frame) therefore comprises $K \cdot N$ complex channel uses.
A cyclic prefix (CP) of length $L \leq K$ is prepended to each OFDM symbol, and is assumed to cover a duration no shorter than the maximum target delay, so that delays act as cyclic shifts within each OFDM symbol.
The channel input transmitted on the $k$-th subcarrier of the $n$-th OFDM symbol is denoted by $X_{k,n}$.
The CPs are removed at both the communication receiver and the radar sensor through standard OFDM processing \cite{Sturm2011}, and hence do not appear in the signal model hereafter.\footnote{Unlike the communication receiver, the sensor needs no synchronization, since it is co-located with the transmitter and shares its clock. Hence, it aligns its observation windows with the transmitted OFDM symbols, discarding the first $L$ samples of each OFDM symbol interval and retaining the next $K$.}

We choose to focus on a frequency-flat communication channel that remains fixed throughout the transmission block.
This simplifying assumption de-emphasizes potential complications arising from frequency selectivity of the communication channel, and instead, reserves the focus for making concrete analytical conclusions about the ISAC trade-off in the most basic setting.
We assume the channel response is known to the receiver through an initial access phase conducted prior to transmission.
After equalization, at the $k$-th subcarrier of the $n$-th OFDM symbol, the communication receiver observes
\begin{equation}
    Y_{k,n} = X_{k,n} + Z_{k,n} \label{eq:comm_signal}
\end{equation}
for $k=0,1,\dots,K-1$ and $n=0,1,\dots,N-1$, where $Z_{k,n} \sim \CN(0,\sigma^2)$ denotes circularly symmetric complex Gaussian noise, i.i.d.\ across subcarriers and OFDM symbols.

In a given transmission block of size $K \times N$, the transmitter aims to convey a message $W$ drawn uniformly at random from a message set $\mathcal{M} \triangleq \{1,2,\ldots,M\}$.
Given the message $W=w$, the transmitter sends the codeword $\bm{x}(w) \in \mathbb{C}^{K \times N}$, whose $(k,n)$-th entry is $x_{k,n}(w)$.
The codebook is the set of all codewords $\bm{\mathcal{C}} \triangleq \{ \bm{x}(1), \bm{x}(2), \dots, \bm{x}(M) \}$ and the corresponding communication rate is given by $\frac{1}{KN}\log M$ nats per channel use.
Based on the received block of channel outputs $\{Y_{k,n}: k = 0,\ldots,K-1, \; n = 0,\ldots,N-1\}$, the receiver produces an estimate $\hat{W}$ of the transmitted message. The communication reliability is measured by the maximal decoding error probability $p_{\mathrm{e}} \triangleq \max_{w \in \mathcal{M}} \Prb[ \hat{W} \neq W \mid W = w ]$.
Moreover, each codeword is subject to a power constraint and to an ISL constraint, where the latter is imposed by the sensing requirements. Both constraints are specified next.
\subsection{Power and ISL constraints}
\label{subsec:power_and_ISL}
For ease of notation, we first define the empirical $\ell$-th moment of a codeword $\bm{x} \in \bm{\mathcal{C}}$ as
\begin{equation}
    \hat{\mu}_\ell(\bm{x}) \triangleq \frac{1}{KN} \sum_{k=0}^{K-1} \sum_{n=0}^{N-1} |x_{k,n}|^{\ell}.
\end{equation}
The power constraint on the codewords is
\begin{equation}
    \hat{\mu}_2(\bm{x}) \leq P
    \label{eq:power}
\end{equation}
for every $\bm{x} \in \bm{\mathcal{C}}$, where $P \geq 0$ is the power budget.

We now formalize the ISL constraint, which ensures that each codeword is also a \emph{good} probing signal, depending on the sensing requirement.
To this end, we first describe how delays and Doppler shifts act on a codeword.
As discussed previously, owing to the CP, the echo of a target in delay bin $i$ acts as a cyclic shift of each OFDM symbol by $i$ samples in the time domain.
Equivalently, in the frequency domain, this multiplies the input $x_{k,n}$ on the $k$-th subcarrier by $\exp(-\imag \, 2\pi k i/K)$ for $k=0,1,\dots,K-1$, i.e., it induces a linear phase across subcarriers.
Note that delay bin $i$ corresponds to the delay $\tau = i/(K \Delta f)$, where $\Delta f$ is the subcarrier spacing, and hence to the range $c \cdot \tau/2$, where $c$ is the speed of light.

We further adopt a low-mobility setup where Doppler shifts are small compared with the subcarrier spacing $\Delta f$ \cite{Sturm2011}, which is relevant in, e.g., indoor sensing \cite{Du2025} and cellular radar imaging \cite{Hu2026}.
This allows us to approximate the Doppler-induced phase as constant within each OFDM symbol, so that it evolves in a staircase manner: it increases by a fixed step from one OFDM symbol to the next.
Thus, the echo of a target in Doppler bin $j$ multiplies the input $x_{k,n}$ by $\exp(\imag \, 2\pi n j/N)$ for $n=0,1,\dots,N-1$, i.e., it induces a linear phase across OFDM symbols.
Similar to the delay-range relationship, Doppler bin $j$ corresponds to the Doppler shift $f_{\mathrm{D}} = j/(N T_{\mathrm{s}})$, where $T_{\mathrm{s}} \triangleq (K+L)/(K \Delta f)$ is the OFDM symbol duration including the CP, and hence to the radial velocity $c \cdot f_{\mathrm{D}}/(2 f_{\mathrm{c}})$, where $f_{\mathrm{c}}$ is the carrier frequency.

The model described above is the OFDM counterpart of the \emph{fast-slow time} model of pulsed radar \cite[Sec.~3.1]{Richards2005}, \cite{Zhang2025}.
Under this model, the discrete ambiguity function \cite{Zhang2025} of $\bm{x}$, evaluated at delay bin $i$ and Doppler bin $j$, is the correlation between the transmitted codeword $\bm{x}$ and its copy delayed by $i$ bins and Doppler-shifted by $j$ bins, i.e.,
\begin{align}
    a_{i,j}(\bm{x})
    & \triangleq \frac{1}{KN} \sum_{k=0}^{K-1} \sum_{n=0}^{N-1} x_{k,n}  \Big( x_{k,n} \exp(-\imag \, 2\pi k i/K) \exp(\imag \, 2\pi n j/N) \Big)^{\!*} \notag \\
    & = \frac{1}{KN} \sum_{k=0}^{K-1} \sum_{n=0}^{N-1} |x_{k,n}|^2 \exp \! \Big( \imag \, 2 \pi \Big( \tfrac{ki}{K} - \tfrac{nj}{N} \Big) \Big) \label{eq:amb_func}
\end{align}
where the normalization by $KN$ gives a measure per channel use since we later consider large $K$ and $N$.

In the absence of noise, for a single target located in bin $(0,0)$, the matched-filter output of the sensor at bin $(i,j)$ is, up to the backscatter gain, the ambiguity function $a_{i,j}(\bm{x})$, and a target in any other bin yields a cyclically shifted copy of it.
Accordingly, the pair $(i,j) = (0,0)$ corresponds to the \emph{main lobe}, whereas $(i,j) \neq (0,0)$ correspond to \emph{sidelobes}.
The sidelobes can be interpreted as a measure of how much of an echo spreads into the other bins.
Moreover, \eqref{eq:amb_func} shows that the ambiguity function is the two-dimensional discrete Fourier transform of the power profile of a codeword $\bm{x}$.
As a result, while constant-modulus codewords, which have a uniform power profile, yield zero sidelobes, a codeword with a non-uniform power profile exhibits non-zero sidelobes.

In radar sensing, a waveform whose ambiguity function has large sidelobes relative to its main lobe is more susceptible to missed detections and false alarms.
The ISL of a codeword $\bm{x}$ is defined as the total power of the ambiguity function sidelobes, and therefore serves as a natural sensing cost \cite{Zhang2025}, given by
\begin{align}
\label{eq:ISL_def}
    \mathrm{ISL}(\bm{x}) & \triangleq \bigg( \sum_{i=0}^{K-1} \sum_{j=0}^{N-1} |a_{i,j}(\bm{x})|^2 \bigg) - |a_{0,0}(\bm{x})|^2 \\
    \label{eq:Parseval}
    & = \hat{\mu}_4(\bm{x}) - \big( \hat{\mu}_2(\bm{x}) \big)^2
\end{align}
where \eqref{eq:Parseval} follows since $\sum_{i,j} |a_{i,j}(\bm{x})|^2 = \hat{\mu}_4(\bm{x})$ by Parseval's theorem and $a_{0,0}(\bm{x}) = \hat{\mu}_2(\bm{x})$ by \eqref{eq:amb_func}.
That is, the main lobe is the empirical mean and the ISL is the empirical variance of the power profile $|x_{k,n}|^2$.
Although only the bins within the maximum delay and Doppler shift correspond to physical targets, the sum in \eqref{eq:ISL_def} runs over all bins, so that the ISL upper-bounds the total sidelobe power in the region of interest and admits the closed form in \eqref{eq:Parseval}.

The ISL has units of power-squared and scales with the transmit power.
Following common practice in radar \cite{Golay1977, Stoica2009, Zhang2025}, we normalize the ISL by the main-lobe power $|a_{0,0}(\bm{x})|^2 = (\hat{\mu}_2(\bm{x}))^2$.
This yields a cost that reflects the \emph{shape} of the ambiguity function rather than its scaling, and we impose it on every codeword as the normalized ISL constraint
\begin{equation}
    \frac{\mathrm{ISL}(\bm{x})}{|a_{0,0}(\bm{x})|^2}
    = \frac{\hat{\mu}_4(\bm{x})}{\big( \hat{\mu}_2(\bm{x}) \big)^2} - 1 \; \leq \; S
    \label{eq:isl}
\end{equation}
for every $\bm{x} \in \bm{\mathcal{C}}$, where $S \geq 0$ is the (normalized) ISL budget.
Hence, the ISL cost is governed by the empirical second and fourth moments of the
codeword, and \eqref{eq:isl} can equivalently be seen as a constraint on the \emph{empirical kurtosis}.
Note that a larger ISL budget admits codewords with larger power variations, which raise the sidelobes and thus incur a higher sensing cost, but it also enlarges the set of admissible codebooks, which can only increase the communication rate.

\subsection{Capacity}
We are interested in the performance limits of such cost-constrained OFDM-based ISAC schemes in the asymptotic regime of large transmission blocks. Achievable rates and capacity are defined in what follows by taking the number of complex signaling dimensions $KN$ as the transmission block-length.

A rate $R$ is said to be \emph{achievable} under power budget $P$ and ISL budget $S$ if there exists a sequence of codebooks whose codewords satisfy \eqref{eq:power} and \eqref{eq:isl}, such that the rate $\frac{1}{KN} \log M$ tends to $R$ and the maximal decoding error probability $p_{\mathrm{e}}$ vanishes as $K,N \to \infty$.
The capacity is the supremum of all achievable rates.
Since the channel is memoryless and the constraints are imposed on the empirical moments of each codeword, the capacity admits a single-letter characterization, as stated next.
\begin{proposition}
    \label{prop:coding}
    The capacity under power budget $P$ and ISL budget $S$ equals $C(P,S)$ in \eqref{eq:capacity}.
\end{proposition}
The achievability part of Proposition~\ref{prop:coding} is standard, and can be shown using cost-constrained codes through the extended Feinstein's lemma \cite[Thm.~20.7]{Polyanskiy2025}.
The converse part, however, requires a little more work, as the kurtosis constraint in \eqref{eq:capacity} is not linear in the input distribution, and codewords may have different powers.
Therefore, the standard cost-constrained converse argument, which passes to the averaged input distribution through the concavity of mutual information, does not directly apply. This is because averaging codewords of different powers can increase the kurtosis, so the averaged input need not satisfy the kurtosis constraint.
A proof that circumvents this issue is presented in Appendix~\ref{app:coding}.

Note that the second-moment constraint in \eqref{eq:capacity} arises from the per-codeword power constraint \eqref{eq:power}, and the kurtosis constraint from the per-codeword ISL constraint \eqref{eq:isl}.
It can further be shown that the optimal input satisfies the power constraint with equality.
Therefore, without loss of optimality, the supremum in \eqref{eq:capacity} can be taken over the set of input distributions
\begin{equation}
    \mathcal{F}_{X}(P,S) \triangleq \big\{F_X : \E[|X|^2] = P, \ \E[|X|^4] \leq (1+S)P^2 \big\}
    \label{eq:input_set}
\end{equation}
which is convex since, with the power fixed, the kurtosis constraint becomes linear in the input distribution.
Together with the strict concavity of the mutual information in the input distribution, which follows as in the proof of \cite[Prop.~1]{Smith1971}, the convexity of the feasible set implies that the capacity-achieving input is unique.
Finally, we define the SNR $\rho \triangleq P/\sigma^2$ and, without loss of generality, set $\sigma^2 = 1$, so that $P = \rho$. In what follows, we write the capacity as $C(\rho,S)$ and the feasible set as $\mathcal{F}_X(\rho,S)$.

\begin{remark}
\label{remark:asymptotic}
We now show that invoking the asymptotic regime of large $K$ and $N$ is compatible with our signal model, in which a target occupies a fixed delay-Doppler bin throughout a transmission block; and is in line with practical settings.
For a fixed CP ratio $\gamma_{\mathrm{CP}} \triangleq L/K$ and a fixed small ratio $\gamma_{\mathrm{D}}$ between the maximum Doppler shift and the subcarrier spacing (in accordance with the low-mobility assumption), the maximum range and speed are $c \cdot \gamma_{\mathrm{CP}}/(2\Delta f)$ and $c \cdot \gamma_{\mathrm{D}} \, \Delta f/(2f_{\mathrm{c}})$, regardless of $K$ and $N$.

For a cellular system operating with $f_{\mathrm{c}} = 7$~GHz, $\Delta f = 60$~kHz with normal CP (i.e., $\gamma_{\mathrm{CP}} \approx 0.07$ \cite[Tab.~4.2-1, Sec.~5.3.1]{3GPP38211}), and $\gamma_{\mathrm{D}} = 0.01$, our model covers targets up to about $175$~m and $46$~km/h.
With $K = 2048$ (i.e., a bandwidth of about $123$~MHz) and $N = 1024$, a transmission block (or frame) comprises about $2 \cdot 10^6$ channel uses, yet lasts only $N T_{\mathrm{s}} \approx 18$~ms. Within this duration, a target moving at a speed of $46$~km/h travels about $0.23$~m, which is well below the range resolution of $c/(2 K \Delta f) \approx 1.2$~m.
Moreover, within $18$~ms, the velocity of a target changes negligibly compared with the velocity resolution of $c/(2 f_{\mathrm{c}} N T_{\mathrm{s}}) \approx 4$~km/h.
Therefore, block sizes large enough to justify asymptotic analysis are compatible with the considered model, and yield resolutions comparable with those required by 3GPP for outdoor object detection and tracking, e.g., $1$~m and $3.6$~km/h \cite[Tab.~6.2-1]{3GPP22137}.
\end{remark}

\section{Optimal Signaling}
\label{sec:optimal}
We now study the optimal input distribution that achieves capacity, and denote the capacity-achieving input by $X^{\star}$.
Let us focus first on the optimal input phase, which can be shown to be uniform on $[-\pi,\pi)$ and independent of its amplitude, i.e., $X^{\star}$ is circularly symmetric \cite{Shamai1995}.
Indeed, since the noise $Z$ is circularly symmetric and the constraints depend only on the amplitude, rotating $X^{\star}$ by any fixed phase yields a feasible input with the same mutual information.
By uniqueness, every such rotation has the same distribution as $X^{\star}$, and a distribution that is invariant under all rotations is circularly symmetric.

The distribution of the optimal input amplitude, in contrast, depends strongly on the ISL regime specified by $S$, which we treat in detail next.
We start with the two extreme ISAC trade-off endpoints: the communication-optimal point, where the ISL constraint is inactive, and the sensing-optimal point, where the ISL budget takes on its minimal value of zero.

\subsection{Communication-optimal endpoint}
\label{sec:comm_optimal}
Without the fourth-moment constraint, the capacity-achieving input in \eqref{eq:capacity} is complex
Gaussian, i.e., $X_{\mathrm{G}} \sim \CN(0,\rho)$, for which $\E[|X_{\mathrm{G}}|^4] = 2\rho^2$ and $\kappa_{X_{\mathrm{G}}} = 2$.
Therefore, the Gaussian input $X_{\mathrm{G}}$ is feasible, and thus optimal, whenever $S \geq 1$, giving
\begin{equation}
    C(\rho,S) = \log ( 1 + \rho ) \triangleq C_{\mathrm{G}}(\rho),
    \qquad S \geq 1.
    \label{eq:cap_comm}
\end{equation}
The communication-optimal endpoint is specified by $S=1$, the smallest ISL budget at which the rate $C_{\mathrm{G}}(\rho)$ is attained.

\subsection{Sensing-optimal endpoint}
\label{sec:sens_optimal}
We now turn to the other extreme. The sensing-optimal endpoint occurs at zero ISL, i.e., $S = 0$.
In this case, the fourth-moment constraint becomes $\E[|X|^4] \leq \rho^2$. On the other hand, Jensen's inequality gives $\E[|X|^4] \geq (\E[|X|^2])^2 = \rho^2$, with equality only if $|X|$ is constant almost surely.
Combining the two, we conclude that the input must be constant modulus for $S = 0$. 

Using the circular-symmetry argument above, the optimal input in this case is given by $X_{\mathrm{CM}} = \sqrt{\rho}\, e^{\imag \Theta}$, with $\Theta \sim \mathcal{U}[-\pi,\pi)$ being a uniform phase, i.e., a single ring. 
Let the induced output be denoted as $Y_{\mathrm{CM}} \triangleq X_{\mathrm{CM}} + Z$.
The corresponding sensing-optimal capacity \cite{Wyner1966} is given by
\begin{equation}
    C(\rho,0) = 2\rho - \E \big[ \log I_0 \big( 2\sqrt{\rho} \, |Y_{\mathrm{CM}}| \big) \big] \triangleq C_{\mathrm{CM}}(\rho) \label{eq:cm_rate}
\end{equation}
where $I_0(\cdot)$ is the modified Bessel function of the first kind with order zero, and $|Y_{\mathrm{CM}}|$ follows the Rician distribution with density
\begin{equation}
    f_{|Y_{\mathrm{CM}}|}(w) = 2w \, e^{- (w^2 + \rho)} I_0 \big( 2 w \sqrt{\rho} \big). \label{eq:output_mag_marginal}
\end{equation}

\subsection{Intermediate regime}
\label{subsec:intermediate_regime}
Between the two extremes lies the intermediate regime $0 < S < 1$, in which the fourth-moment constraint in \eqref{eq:input_set} turns out to be active, as we establish next.
\begin{lemma}
    \label{lemma:fourth_moment}
    The capacity-achieving input $X^{\star}$ satisfies $\E[|X^{\star}|^4] = (1+S) \rho^2$ when $0 < S < 1$.
\end{lemma}
\begin{proof}
We prove the lemma by contradiction. 
Let $I(F_X) \triangleq I(X;Y)$ denote the mutual information induced by the input distribution $F_X$.
Suppose that the optimal input does not exhaust the ISL budget, i.e., $\E[|X^{\star}|^4] < (1+S) \rho^2 < 2 \rho^2$.
Let $\epsilon \in (0,1)$ and consider the mixture
\begin{equation}
    F_{X_{\epsilon}} \triangleq (1-\epsilon) \, F_{X^{\star}} + \epsilon \, F_{X_{\mathrm{G}}}
\end{equation}
which satisfies $\E[|X_{\epsilon}|^2] = \rho$ and $\E[|X_{\epsilon}|^4] = (1-\epsilon) \E[|X^{\star}|^4] + \epsilon \, 2\rho^2$.
Hence, $X_{\epsilon}$ is feasible for all sufficiently small $\epsilon > 0$.
Using the concavity of mutual information in the input distribution, we can write
\begin{align}
    I(F_{X_{\epsilon}}) 
    &\geq (1-\epsilon) \, I(F_{X^{\star}}) + \epsilon \, I(F_{X_{\mathrm{G}}}) \\
    &= C(\rho,S) + \epsilon  \big[ C_{\mathrm{G}}(\rho) - C(\rho,S) \big] \label{eq:fourth_mom1} \\
    &> C(\rho,S). \label{eq:fourth_mom}
\end{align}
Here, \eqref{eq:fourth_mom1} follows since $I(F_{X^{\star}}) = C(\rho,S)$ due to its optimality, and $I(F_{X_{\mathrm{G}}}) = C_{\mathrm{G}}(\rho)$.
Finally, \eqref{eq:fourth_mom} follows since $C_{\mathrm{G}}(\rho) > C(\rho,S)$ for $S < 1$, as $X_{\mathrm{G}}$ is the unique optimal input under the power constraint alone and is not feasible.
Hence, perturbing the optimal input distribution with a Gaussian distribution strictly increases the rate, which contradicts the optimality of $X^{\star}$.
\end{proof}

Having established that the fourth-moment constraint is active, we now describe the structure of the capacity-achieving input.
\begin{proposition}
\label{prop:discrete_amplitude}
    For $0 < S < 1$, the amplitude of the capacity-achieving input is discrete with finitely many mass points, i.e., the capacity-achieving input consists of finitely many concentric rings.
\end{proposition}
Given that the fourth-moment constraint is active, Proposition~\ref{prop:discrete_amplitude} follows as a special case of \cite[Thm.~1]{Gursoy2005}, where Gursoy \emph{et al.} consider the more general non-coherent Rician fading channel (see the discussion following their theorem).
Note that in \cite{Gursoy2005}, conditions under which the fourth-moment constraint is active are not explicitly established. Lemma~\ref{lemma:fourth_moment} resolves this issue for our setting.
For completeness, we provide a self-contained proof for Proposition~\ref{prop:discrete_amplitude} in Appendix~\ref{app:discrete_amplitude}.

The result in Proposition~\ref{prop:discrete_amplitude} is reminiscent of the classical result of Shamai and Bar-David \cite{Shamai1995}, who showed that the capacity-achieving input of the complex AWGN channel under average- and peak-power constraints has the same structure, building on Smith's earlier result \cite{Smith1971} for the real channel.
The proof in Appendix~\ref{app:discrete_amplitude} first shows that the support of the optimal input amplitude is bounded, as in \cite{Gursoy2005}, and then that it is finite, as in \cite{Smith1971, Shamai1995}.
In the latter works, boundedness is given directly by the peak-power constraint, whereas here it follows from the fourth-moment constraint.

Note that Proposition~\ref{prop:discrete_amplitude} specifies the structure of the capacity-achieving input in the intermediate regime, but not the number of rings, their radii, or their probability masses.
Neither the capacity nor the capacity-achieving input is known in closed form, and both must be computed numerically, for which a procedure is given in Appendix~\ref{app:optimization}.
It is also worthwhile noting that for the amplitude-constrained AWGN channel, the number of mass points of the capacity-achieving input has been bounded from above and below in \cite{Dytso2020, Wang2026}, and how its support evolves with the amplitude constraint has been studied in \cite{Barletta2026}; whereas for the kurtosis (or fourth-moment) constraint, these questions remain open.

\begin{remark}
\label{remark:apsk}
Recent constellation-shaping studies for ISAC have empirically found amplitude phase-shift keying (APSK) geometries to perform well in the intermediate ISL regime (i.e., $0 < S < 1$) \cite{Geiger2026, Shao2026, Keshavarzchafjiri2026}. 
The characterization in Proposition~\ref{prop:discrete_amplitude} provides a capacity-theoretic justification for these observations, as the capacity-achieving input consists of concentric rings whose natural finite-cardinality realization is an APSK constellation.
At the sensing-optimal endpoint, the rings collapse to a single radius with continuous uniform phase, whose finite-cardinality counterpart is phase-shift keying (PSK). This is consistent with PSK having been argued to be the sensing-optimal
constellation \cite{Du2024, FLiu2025, Geiger2026}.
\end{remark}

\section{Capacity Bounds}
\label{sec:bounds}
Since the capacity does not admit an explicit closed-form expression, conclusions that hold for all SNRs and ISL budgets require analytical bounds, which are central to our main result.
Here, we consider two capacity bounds built on the maximum-entropy principle: an upper bound obtained by maximizing the output differential entropy over a relaxed set of distributions, similar to \cite{McKellips2004}, and a lower bound obtained through the entropy power inequality under a maximum-entropy input, similar to \cite{Lapidoth2009, Thangaraj2017}.
These bounds were first considered under a kurtosis constraint in \cite{Geiger2026} to benchmark constellation-shaping schemes.

In what follows, we express the bounds in new equivalent forms through the Gaussian capacity, with a rate penalty and an SNR penalty, respectively, both determined by the maximum differential entropy under a kurtosis constraint.
To this end, we define the maximum differential entropy of a unit-power complex random variable with kurtosis at most $\kappa \in [1,2]$ as
\begin{equation}
\label{eq:h_max}
\begin{aligned}
    h_{\max}(\kappa) \triangleq \, \sup_{F_U} \ h(&U) \\
    \mathrm{s.t.} \ \ \E[|U|^2] &= 1 \\
    \E[|U|^4] &\leq \kappa.
\end{aligned}
\end{equation}
It is readily seen that $h_{\max}$ is non-decreasing in $\kappa$, and hence
\begin{equation}
    h_{\max}(\kappa) \leq h_{\max}(2) = \log(\pi e) \label{eq:hmax_gaussian}
\end{equation}
where the upper bound is attained by $U \sim \CN(0,1)$.
More generally, the supremum in \eqref{eq:h_max} is attained by the unique density
\begin{equation}
    f_U(u) = \frac{1}{\gamma} \exp \big( \! - \alpha |u|^2 - \beta |u|^4 \big) \label{eq:maxent_pdf}
\end{equation}
where $\alpha \in \mathbb{R}$ and $\beta > 0$ are such that both constraints in \eqref{eq:h_max} hold with equality \cite[Ch.~12]{Cover2006}, and $\gamma > 0$ is the normalization constant.
Although $\alpha$ and $\beta$ (and hence, $h_{\max}$) have no closed form, they can be evaluated numerically by solving a single scalar equation.
In Appendix~\ref{app:max_entropy}, we explain how to compute $\alpha$ and $\beta$, show that they exist for every $\kappa \in (1,2)$, and establish the continuity of $h_{\max}$.

To apply \eqref{eq:h_max} to inputs and outputs of arbitrary power, we use the scaling property of differential entropy \cite[eq.~(8.71)]{Cover2006}, i.e.,
\begin{equation}
    h \big( \sqrt{\mu_2} \, U \big) = \log \mu_2 + h(U)
\end{equation}
which yields the maximum differential entropy under arbitrary moment constraints $\mu_2$ and $\mu_4$ as
\begin{equation}
    \sup_{F_U:\ \E[|U|^2] = \mu_2,\ \E[|U|^4] \leq \mu_4} h(U) = \log \mu_2 + h_{\max} \big(\mu_4/\mu_2^2 \big). \label{eq:hmax_scaling}
\end{equation}

We now identify the moment constraints that a feasible input imposes on the output.
Since the noise $Z \sim \CN(0,1)$ is circularly symmetric and independent of the input $X$, every output $Y$ induced by a feasible input \eqref{eq:input_set} lies in the set 
\begin{equation}
    \mathcal{F}_Y(\rho,S) \triangleq \big\{ F_Y : \E[|Y|^2] = 1+\rho, \ \E[|Y|^4] \leq (1+S)\rho^2 + 4\rho + 2 \big\} \label{eq:output_set}
\end{equation}
whose elements have kurtosis at most
\begin{equation}
    \kappa_Y(\rho,S) \triangleq \frac{(1+S)\rho^2 + 4\rho + 2}{(1+\rho)^2} = 2 - (1-S) \bigg( \frac{\rho}{1+\rho} \bigg)^{\!\!2}. \label{eq:output_kurtosis}
\end{equation}
The capacity can be upper-bounded by maximizing the output differential entropy over $\mathcal{F}_Y(\rho,S)$ \eqref{eq:output_set}, and lower-bounded by the entropy power inequality \cite[Thm.~17.7.3]{Cover2006} through maximizing the input differential entropy over $\mathcal{F}_X(\rho,S)$ \eqref{eq:input_set}, which gives
\begin{align}
    C(\rho,S) &\leq C_{\mathrm{ub}}(\rho,S) \triangleq \sup_{F_Y \in \mathcal{F}_Y(\rho,S)} h(Y) - h(Z) \label{eq:ub_original} \\
    C(\rho,S) &\geq C_{\mathrm{lb}}(\rho,S) \triangleq \sup_{F_X \in \mathcal{F}_X(\rho,S)} \log \! \big( e^{h(X)} + e^{h(Z)} \big) - h(Z) \label{eq:lb_original}
\end{align}
where $h(Z) = \log(\pi e)$.
Next, we express \eqref{eq:ub_original} and \eqref{eq:lb_original} in terms of the maximum entropy function $h_{\max}$.
\begin{proposition}
\label{prop:bounds}
For $\rho \geq 0$ and $S \in [0,1]$, the bounds on the capacity can be expressed as 
\begin{align}
    C_{\mathrm{ub}}(\rho,S) &= C_{\mathrm{G}}(\rho) - \big[ \log(\pi e) - h_{\max}\big(\kappa_Y(\rho,S)\big) \big], \label{eq:upperbound} \\
    C_{\mathrm{lb}}(\rho,S) &= C_{\mathrm{G}} \bigg( \frac{e^{h_{\max}(1+S)}}{\pi e} \, \rho \bigg). \label{eq:lowerbound}
\end{align}
\end{proposition}
\begin{proof}
For the upper bound, we apply \eqref{eq:hmax_scaling} with $\mu_2 = 1+\rho$ and $\mu_4 = (1+S)\rho^2 + 4\rho + 2$, for which $\mu_4/\mu_2^2 = \kappa_Y(\rho,S)$ by \eqref{eq:output_kurtosis}.
This gives the maximum output entropy
\begin{equation}
    \sup_{F_Y \in \mathcal{F}_Y(\rho,S)} h(Y) = \log(1+\rho) + h_{\max}\big(\kappa_Y(\rho,S)\big). \label{eq:maxent_output}
\end{equation}
Substituting \eqref{eq:maxent_output} into \eqref{eq:ub_original} yields \eqref{eq:upperbound}.

For the lower bound, setting $\mu_2 = \rho$ and $\mu_4 = (1+S)\rho^2$ in \eqref{eq:hmax_scaling} yields the maximum input entropy
\begin{equation}
    \sup_{F_X \in \mathcal{F}_X(\rho,S)} h(X) = \log \rho + h_{\max}(1+S). \label{eq:maxent_input}
\end{equation}
Since the objective in \eqref{eq:lb_original} is increasing in $h(X)$, substituting \eqref{eq:maxent_input} into it yields \eqref{eq:lowerbound}.
\end{proof}
In Proposition~\ref{prop:bounds}, each bound is expressed through the Gaussian capacity with a penalty, and $h_{\max}$ is the only part that is not available in closed form.
Due to \eqref{eq:hmax_gaussian}, the rate penalty in \eqref{eq:upperbound} is non-negative, i.e., $\log(\pi e) - h_{\max}(\kappa_Y(\rho,S)) \geq 0$, and the SNR penalty factor in \eqref{eq:lowerbound} is at most one, i.e., $e^{h_{\max}(1+S)}/(\pi e) \leq 1$.
As $S \to 1$, both penalties disappear, and the bounds coincide with $C_{\mathrm{G}}(\rho)$.
As $S \to 0$, on the other hand, the maximum-entropy distribution \eqref{eq:maxent_pdf} converges to a ring with unit kurtosis, which does not admit a pdf, so that $h_{\max}(1+S) \to -\infty$ (see also an upper bound on $h_{\max}$ in \eqref{eq:feasible_bound}) and $C_{\mathrm{lb}} \to 0$, i.e., the lower bound becomes uninformative.
Moreover, the upper bound need not be achievable, since the existence of an input that induces the maximum-entropy output is not guaranteed.
\section{Superposition Signaling}
\label{sec:superposition}
We now provide a detailed description and analysis of our proposed signaling strategy, which superimposes the communication-optimal and sensing-optimal inputs with a tunable power split.
As we shall see, the scheme is easy to analyze and strikes a trade-off between communication and sensing through a single power-allocation parameter.
Recall from \eqref{eq:superposition} that, for $\lambda \in [0,1]$, the superposition input is $X_{\lambda} = \sqrt{1-\lambda} \, X_{\mathrm{G}} + \sqrt{\lambda} \, X_{\mathrm{CM}}$, where $X_{\mathrm{G}} \sim \CN(0,\rho)$, $X_{\mathrm{CM}} = \sqrt{\rho}\, e^{\imag \Theta}$ with $\Theta \sim \mathcal{U}[-\pi,\pi)$, and $X_{\mathrm{G}}$ and $\Theta$ are independent.
Since both components of the superposition input are independent, zero-mean, and circularly symmetric, its second and fourth moments are given by
\begin{align}
    \E \big[|X_{\lambda}|^2 \big] &= \rho, \\
    \E \big[|X_{\lambda}|^4 \big] &= \big( 2-\lambda^2 \big)\,\rho^2. \label{eq:fourth-moment_SP}
\end{align}
Hence, the kurtosis of the superposition input is $\kappa_{X_{\lambda}} = 2 - \lambda^2$, which decreases from two at $\lambda = 0$, where $X_{\lambda}$ is the Gaussian input, to one at $\lambda = 1$, where $X_{\lambda}$ is constant modulus.
That is, the power split $\lambda$ directly controls the sensing cost.
Next, we focus on the achievable rate under this scheme.

\subsection{Achievable rate and successive decoding}
We decompose the mutual information under the superposition input as
\begin{align}
    I(X_{\lambda};Y)
    &= I(X_{\lambda}, X_{\mathrm{CM}} ; Y) \label{eq:spmi0} \\
    &= I(X_{\mathrm{CM}};Y) + I(X_{\lambda};Y \mid X_{\mathrm{CM}}) \label{eq:spmi1} \\
    &= I(X_{\mathrm{CM}}; Y) + I(X_{\mathrm{G}}; \sqrt{1-\lambda} \, X_{\mathrm{G}} + Z) \label{eq:spmi2}
\end{align}
where \eqref{eq:spmi0} holds due to the Markov chain
$X_{\mathrm{CM}} \to X_{\lambda} \to Y$, \eqref{eq:spmi1} from the chain rule, and \eqref{eq:spmi2} since $X_{\mathrm{G}}$ is independent of $X_{\mathrm{CM}}$.
The term $I(X_{\mathrm{CM}};Y)$ is exactly the capacity under constant-modulus signaling with an SNR of $\lambda \rho / ((1-\lambda) \rho + 1)$, resulting from treating the Gaussian input component as additional noise.
On the other hand, $I(X_{\mathrm{G}};\sqrt{1-\lambda} \, X_{\mathrm{G}}+Z)$ is the capacity under Gaussian signaling at a reduced SNR of $(1-\lambda)\rho$.
From the above, we see that the achievable rate for a power split $\lambda$ is given by
\begin{equation}
    I(X_{\lambda};Y)
    = C_{\mathrm{CM}} \bigg( \frac{\lambda \rho}{1+(1-\lambda) \rho} \bigg) + C_{\mathrm{G}} \big( (1-\lambda) \rho \big) \label{eq:sp_MI}
\end{equation}
which clearly represents the contributions of each component in the superposition input \eqref{eq:superposition}.

The above decomposition admits a natural interpretation in terms of superposition coding and successive decoding.
In particular, a scheme can be constructed by independently generating a
sensing-optimal codebook at a rate below $I(X_{\mathrm{CM}}; Y)$ and a
communication-optimal codebook at a rate below
$I(X_{\mathrm{G}};\sqrt{1-\lambda} \, X_{\mathrm{G}}+Z)$.
The message is split into a `CM' component encoded using the first codebook and a `G' component encoded using the second codebook; and the transmitted signal is the superposition of two constituent codewords.
The decoder performs successive decoding, first recovering the CM-codeword while treating the 
G-codeword as noise, then decoding the G-codeword given the CM-codeword.
This incurs no loss in rate performance compared to joint decoding.
Note that the two-codebook and message splitting procedure is an instance of the celebrated rate-splitting scheme \cite{Han1981,Clerckx2016}.
\subsection{Superposition rate}
\begin{figure}[t]
    \centering
    \includegraphics[width=\linewidth]{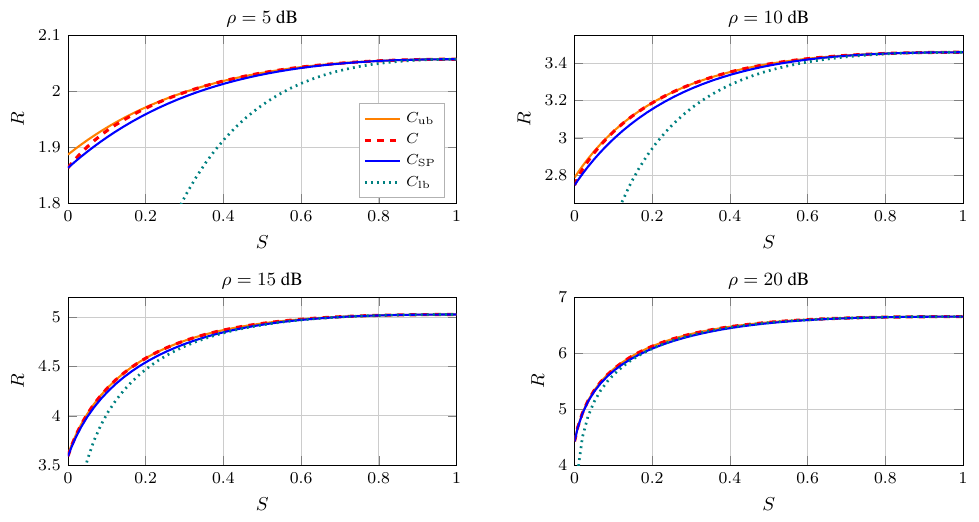}
    \caption{Superposition rate against the capacity, and its upper and lower bounds.}
    \label{fig:rates}
\end{figure}

We define the \emph{superposition rate} as the maximum achievable rate with the superposition input under fixed power and ISL constraints, i.e.,
\begin{equation}
\label{eq:csp_def}
\begin{aligned}
    C_{\mathrm{SP}}(\rho,S)
    \triangleq \ \sup_{\lambda \in [0,1]} \ I(X_{\lambda}&;Y) \\
    \mathrm{s.t.} \ \ \E[|X_{\lambda}|^4] &\leq (1+S)\rho^2
\end{aligned}
\end{equation}
where $\E[|X_{\lambda}|^2] = \rho$ by construction.
Next, we characterize the superposition rate.
\begin{proposition}
    \label{prop:sp_rate}
    For $\rho \geq 0$ and $S \in [0,1]$, the superposition rate is given by
    \begin{equation}
        C_{\mathrm{SP}}(\rho,S)
        = I(X_{\sqrt{1-S}};Y)
        = C_{\mathrm{CM}} \bigg( \frac{\sqrt{1-S} \, \rho}{1 + \big(1-\sqrt{1-S} \big)\rho} \bigg) + C_{\mathrm{G}} \Big( \big(1-\sqrt{1-S} \big) \rho \Big). \label{eq:sp_rate}
    \end{equation}
\end{proposition}
\begin{proof}
    Substituting the fourth moment of the superposition input \eqref{eq:fourth-moment_SP} into the constraint in \eqref{eq:csp_def} yields $\lambda \geq \sqrt{1-S}$, which guarantees a minimum power allocated to the constant-modulus component that has a lower kurtosis compared to its Gaussian counterpart.
    Therefore, \eqref{eq:csp_def} can equivalently be written as
    \begin{equation}
        C_{\mathrm{SP}}(\rho,S) = \sup_{\lambda \in [\sqrt{1-S} , \, 1]} I(X_{\lambda};Y). \label{eq:sp_rate_interm0}
    \end{equation}
    Next, we show that $I(X_{\lambda};Y)$ is non-increasing in $\lambda$.
    To this end, it is useful to recognize that the Gaussian capacity admits the same decomposition as the rate under the superposition input \eqref{eq:sp_MI} such that
    \begin{equation}
        C_{\mathrm{G}}(\rho) = C_{\mathrm{G}} \bigg( \frac{\lambda \rho}{1+(1-\lambda) \rho} \bigg) + C_{\mathrm{G}} \big( (1-\lambda) \rho \big) \label{eq:gaus_decomp}
    \end{equation}
    for any $\lambda \in [0,1]$.
    Therefore, using \eqref{eq:gaus_decomp}, we re-write \eqref{eq:sp_MI} as
    \begin{equation}
        I(X_{\lambda};Y) = C_{\mathrm{G}}(\rho) - \bigg[ C_{\mathrm{G}} \bigg( \frac{\lambda \rho}{1+(1-\lambda) \rho} \bigg) - C_{\mathrm{CM}} \bigg( \frac{\lambda \rho}{1+(1-\lambda) \rho} \bigg) \bigg]. \label{eq:sp_rate_interm}
    \end{equation}
    The term inside the brackets in \eqref{eq:sp_rate_interm} is the rate loss of constant-modulus signaling relative to Gaussian signaling at SNR $\lambda \rho / (1+(1-\lambda)\rho)$.
    In Appendix~\ref{app:cm_loss}, we show that this rate loss is non-decreasing in the SNR.
    Since $\lambda \rho/(1+(1-\lambda)\rho)$ is increasing in $\lambda$, $I(X_{\lambda};Y)$ is non-increasing in $\lambda$.
    Therefore, the supremum in \eqref{eq:sp_rate_interm0} is attained at $\lambda = \sqrt{1-S}$, which satisfies the ISL constraint while maximizing the power allocated to the Gaussian component.
    Substituting this value into \eqref{eq:sp_MI} yields \eqref{eq:sp_rate}.
\end{proof}
From Proposition~\ref{prop:sp_rate}, we observe that the superposition scheme requires no numerical optimization, and that its power split $\lambda = \sqrt{1-S}$ is determined by the ISL budget alone, irrespective of the SNR.
The superposition rate, along with the benchmarks discussed so far, is plotted against the ISL budget for different SNRs in Fig.~\ref{fig:rates}.
It can be seen that the upper bound \eqref{eq:upperbound} is close to the capacity across all scenarios, and the superposition scheme follows them closely with a small gap in the intermediate regime.
The lower bound \eqref{eq:lowerbound}, in contrast, becomes loose as expected as $S \to 0$.
Hence, the superposition rate $C_{\mathrm{SP}}$ can be viewed as an alternative capacity lower bound that is fairly tight and easy to evaluate.

\begin{figure}[t]
    \centering
    \includegraphics[width=\linewidth]{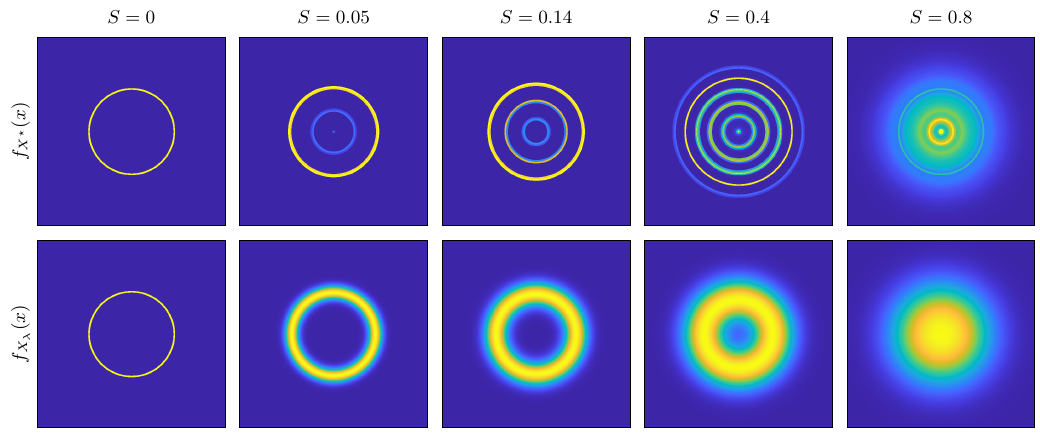}
    \caption{The capacity-achieving input $X^{\star}$ at $\rho = 10$~dB and the superposition input $X_{\lambda}$ with $\lambda=\sqrt{1-S}$ at different ISL budgets $S$.}
    \label{fig:inputs}
\end{figure}
In Fig.~\ref{fig:inputs}, we illustrate the capacity-achieving input and the superposition input distributions.
Both distributions start with a single ring at $S=0$. 
As the ISL constraint is relaxed, the optimal input starts to exhibit the multi-ring structure in line with Proposition~\ref{prop:discrete_amplitude}.
As $S$ increases towards one, the number of rings in the optimal input grows, and both distributions approach a Gaussian.
It is clear that the superposition scheme is capacity-achieving at the two endpoints $S=0$ and $S=1$, whereas a gap is inevitable in the intermediate regime, since the capacity-achieving input is unique and has a discrete amplitude, unlike the superposition input.
As Fig.~\ref{fig:rates} suggests, however, this gap remains small, which we make precise next.

\begin{figure}[t]
    \centering
    \includegraphics[width=0.7\linewidth]{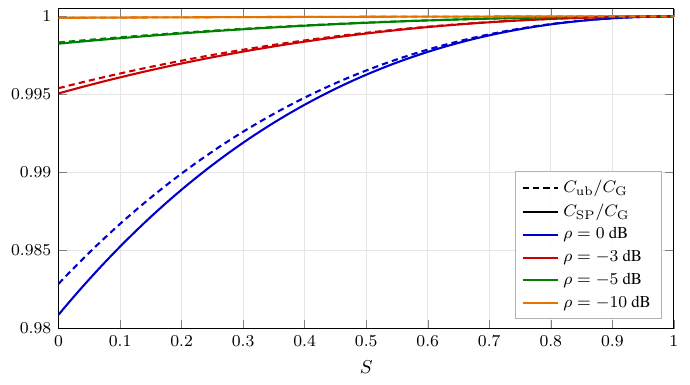}
    \caption{Capacity upper bound and superposition rate, normalized by $C_{\mathrm{G}}$, versus the ISL budget $S$ at low SNR.}
    \label{fig:lowsnr}
\end{figure}

\begin{remark}
    \label{remark:lowsnr}
    In the asymptotically low SNR limit (or equivalently, the wide-band regime), i.e., $\rho \to 0$, the trade-off between communication and sensing vanishes.
    Indeed, for every $S \in [0,1]$, we have
    \begin{equation}
        \frac{C_{\mathrm{CM}}(\rho)}{C_{\mathrm{G}}(\rho)} = \frac{C_{\mathrm{SP}}(\rho,0)}{C_{\mathrm{G}}(\rho)} \leq \frac{C_{\mathrm{SP}}(\rho,S)}{C_{\mathrm{G}}(\rho)} \leq \frac{C(\rho,S)}{C_{\mathrm{G}}(\rho)} \leq 1
    \end{equation}
    where the left-hand side tends to one as $\rho \to 0$.
    This follows since $X_{\mathrm{CM}}$ is a uniform mixture of rotated quadrature phase-shift keying (QPSK) constellations, and is hence both first- and second-order optimal \cite[Thm.~11]{Verdu2002}, i.e., it achieves the minimum energy per bit and the wide-band slope of the Gaussian input.
    The convergence of the normalized rates is illustrated in Fig.~\ref{fig:lowsnr}.
\end{remark}
\subsection{Gap to capacity}
\label{sec:gap}
We now introduce our main result, which characterizes the worst-case gap between the capacity and the superposition rate over all SNRs and ISL budgets.
To this end, we first denote the difference between the capacity upper bound $C_{\mathrm{ub}}$ \eqref{eq:upperbound} and the capacity at $S=0$ by
\begin{align}
    \Delta(\rho) 
    &\triangleq C_{\mathrm{ub}}(\rho,0) - C(\rho,0) \label{eq:delta_def} \\
    &= C_{\mathrm{G}}(\rho) - C_{\mathrm{CM}}(\rho) - \bigg[ \log(\pi e) - h_{\max} \Big( 2 - \big( \tfrac{\rho}{1+\rho} \big)^2 \Big) \bigg] \label{eq:delta}
\end{align}
where \eqref{eq:delta} follows from \eqref{eq:upperbound} and since $C(\rho,0) = C_{\mathrm{CM}}(\rho)$.
From here on, we refer to $\Delta$ as the \emph{slack}.
Note that $\Delta$ is continuous, since $C_{\mathrm{G}}$, $C_{\mathrm{CM}}$ and $h_{\max}$ are continuous.
As we show next, the worst-case gap is characterized through the slack $\Delta$ alone.
\begin{theorem}
    \label{theorem:main}
    The worst-case gap between the capacity and the superposition rate is
    \begin{equation}
        \sup_{\rho \geq 0, \, S \in [0,1]}  C(\rho,S) - C_{\mathrm{SP}}(\rho,S)  \; = \; \sup_{\rho \geq 0} \; \Delta(\rho). \label{eq:main}
    \end{equation}
\end{theorem}
The proof of Theorem~\ref{theorem:main} is presented in Section~\ref{sec:proof_theorem}.
Theorem~\ref{theorem:main} reduces the gap analysis from a two-dimensional problem involving the capacity, which has no explicit form, to the supremum of a function of a single variable.
Nevertheless, since $\Delta$ is not available in closed form, the supremum on the right-hand side of \eqref{eq:main} must be evaluated over the unbounded domain $\rho \geq 0$.
We now show that this evaluation can be carried out by restricting it to a bounded SNR interval. To this end, we define
\begin{align}
    \Delta_{\mathrm{ub}}^{(1)}(\rho) &\triangleq C_{\mathrm{G}}(\rho) - C_{\mathrm{CM}}(\rho) \label{eq:delta1} \\
    \Delta_{\mathrm{ub}}^{(2)}(\rho) &\triangleq \frac{1}{2} \log \! \bigg( 1 + \frac{1}{2\rho} \bigg) + \frac{1}{2} \log \! \bigg( 1 + \frac{4}{\rho} + \pi^2 \rho \, e^{-\rho/4} \bigg) \label{eq:delta2}
\end{align}
whose properties, stated next, allow us to determine such an interval.
\begin{proposition}
    \label{prop:delta_ub}
    For every $\rho \geq 0$, the slack $\Delta$ is bounded as
    \begin{equation}
        \Delta(\rho) \leq \min \! \big\{ \Delta_{\mathrm{ub}}^{(1)}(\rho), \Delta_{\mathrm{ub}}^{(2)}(\rho) \big\}.
    \end{equation}
    Moreover, $\Delta_{\mathrm{ub}}^{(1)}$ is non-decreasing in $\rho$ while $\Delta_{\mathrm{ub}}^{(2)}$ is non-increasing for $\rho \geq 4$, with
    \begin{equation}
        \lim_{\rho \to 0} \, \Delta_{\mathrm{ub}}^{(1)}(\rho) = 0 \quad \text{and} \quad \lim_{\rho \to \infty} \, \Delta_{\mathrm{ub}}^{(2)}(\rho) = 0.
    \end{equation}
\end{proposition}
\begin{figure}[t]
    \centering
    \includegraphics[width=0.7\linewidth]{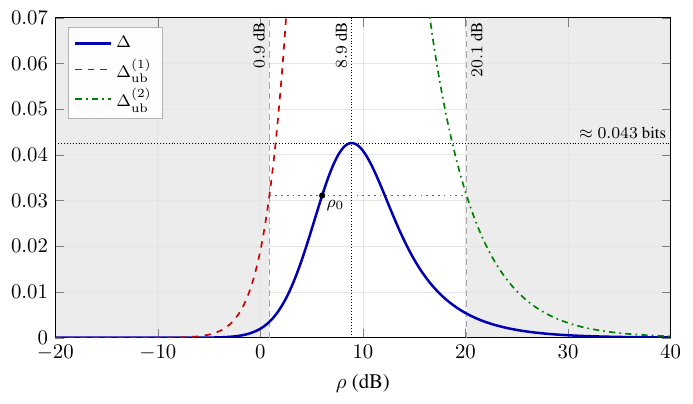}
    \caption{The slack $\Delta$ and its upper bounds.}
    \label{fig:gap}
\end{figure}%
Proposition~\ref{prop:delta_ub} is proved in Section~\ref{sec:proof_prop}, and it allows us to restrict the supremum in \eqref{eq:main} to a bounded interval as follows.
We fix any $\rho_0 \geq 4$, and find $\rho_1 \leq \rho_0$ and $\rho_2 \geq \rho_0$ such that
\begin{equation}
    \Delta_{\mathrm{ub}}^{(1)}(\rho_1) = \Delta_{\mathrm{ub}}^{(2)}(\rho_2) = \Delta(\rho_0). \label{eq:condition}
\end{equation}
Such $\rho_1$ and $\rho_2$ always exist since $\Delta_{\mathrm{ub}}^{(1)}$ and $\Delta_{\mathrm{ub}}^{(2)}$ are continuous upper bounds on $\Delta$ that vanish at their respective ends.
Due to monotonicity, $\rho_1$ and $\rho_2$ can be found by bisection. Moreover, we have
\begin{align}
    \Delta(\rho) &\leq \Delta_{\mathrm{ub}}^{(1)}(\rho) \leq \Delta_{\mathrm{ub}}^{(1)}(\rho_1) = \Delta(\rho_0) \quad \text{for } \rho \leq \rho_1, \label{eq:interval1} \\
    \Delta(\rho) &\leq \Delta_{\mathrm{ub}}^{(2)}(\rho) \leq \Delta_{\mathrm{ub}}^{(2)}(\rho_2) = \Delta(\rho_0) \quad \text{for } \rho \geq \rho_2. \label{eq:interval2}
\end{align}
Since $\rho_0 \in [\rho_1,\rho_2]$, \eqref{eq:interval1} and \eqref{eq:interval2} imply that $\Delta$ attains its maximum in this interval, i.e.,
\begin{equation}
    \sup_{\rho \geq 0} \, \Delta(\rho) = \max_{\rho_1 \leq \rho \leq \rho_2} \, \Delta(\rho).
\end{equation}
For instance, starting from $\rho_0 = 4$ ($6$~dB), we have $\Delta(\rho_0) \approx 0.031$~bits, and \eqref{eq:condition} gives $\rho_1 \approx 1.22$ ($0.9$~dB) and $\rho_2 \approx 102.6$ ($20.1$~dB), as illustrated in Fig.~\ref{fig:gap}.
Evaluating $\Delta$ over this interval, we find that its maximum is attained at $\rho \approx 7.8$ ($8.9$~dB).
Combining this with Theorem~\ref{theorem:main} gives
\begin{equation}
    \sup_{\rho \geq 0, \, S \in [0,1]}  C(\rho,S) - C_{\mathrm{SP}}(\rho,S) = \max_{\rho_1 \leq \rho \leq \rho_2} \, \Delta(\rho) \approx 0.043 \text{ bits}
\end{equation}
i.e., the superposition scheme is within $0.043$~bits of the capacity for all SNRs and ISL budgets.

\section{Proof of the Main Result}
\label{sec:proof}
In this section, we prove Theorem~\ref{theorem:main} and Proposition~\ref{prop:delta_ub}.
The proof of Theorem~\ref{theorem:main} rests on a decomposition of the capacity upper bound that mirrors the superposition rate. 
In the proof of Proposition~\ref{prop:delta_ub}, we derive the two bounds on the slack $\Delta$, given in \eqref{eq:delta1} and \eqref{eq:delta2}, and establish their properties.

\subsection{Proof of Theorem~\ref{theorem:main}}
\label{sec:proof_theorem}
We first derive an upper bound on the gap between the capacity and the superposition rate, which shows that the worst-case gap is at most the right-hand side of \eqref{eq:main}.
To this end, we show that $C_{\mathrm{ub}}$ admits the same decomposition as $C_{\mathrm{SP}}$, with a common Gaussian component, so that their difference stems only from the constant-modulus component.
We then show that this upper bound is attained at high SNR.

\subsubsection{Upper bound on the gap}
Recall that the superposition rate \eqref{eq:sp_rate} is the sum of the rates of the two components of the superposition input.
When decoding the constant-modulus component, the Gaussian component acts as additional Gaussian noise, so that its rate is the constant-modulus capacity at a reduced SNR.
We refer to this as the \emph{effective SNR} of the constant-modulus component and denote it by
\begin{equation}
    \tilde{\rho}_{\mathrm{CM}}(\rho,S) \triangleq \frac{ \sqrt{1-S} \, \rho }{ 1 + (1-\sqrt{1-S}) \rho } \in [0,\rho] .  \label{eq:effective_snr}
\end{equation}
The following lemma bounds the gap through the slack $\Delta$ \eqref{eq:delta} evaluated at this effective SNR.
\begin{lemma}
    \label{lemma:gap_upper_bound}
    For every $\rho \geq 0$ and $S \in [0,1]$, the gap to the capacity is bounded as
    \begin{equation}
        C(\rho,S) - C_{\mathrm{SP}}(\rho,S) \leq \Delta \big( \tilde{\rho}_{\mathrm{CM}} (\rho,S) \big). \label{eq:gap_upper_bound}
    \end{equation}
\end{lemma}
\begin{proof}
    For brevity, we write $\tilde{\rho}_{\mathrm{CM}}$ for $\tilde{\rho}_{\mathrm{CM}}(\rho,S)$.
    We first show that the capacity upper bound \eqref{eq:upperbound} admits the same decomposition as the superposition rate \eqref{eq:sp_rate}.
    To this end, it is useful to recognize that
    \begin{equation}
        \kappa_Y(\rho,S) = \kappa_Y \big(\tilde{\rho}_{\mathrm{CM}}(\rho,S),0 \big) \label{eq:kurtosis_identity}
    \end{equation}
    which follows from \eqref{eq:output_kurtosis} and \eqref{eq:effective_snr}.
    That is, the maximum output kurtosis under SNR $\rho$ and ISL budget $S$ is the same as that of a constant-modulus input at the effective SNR $\tilde{\rho}_{\mathrm{CM}}$.
    Next, substituting \eqref{eq:gaus_decomp} with $\lambda = \sqrt{1-S}$ and \eqref{eq:kurtosis_identity} into \eqref{eq:upperbound}, we obtain
    \begin{align}
        C_{\mathrm{ub}}(\rho,S)
        &= C_{\mathrm{G}}(\tilde{\rho}_{\mathrm{CM}}) - \big[ \log(\pi e) - h_{\max}\big(\kappa_Y(\tilde{\rho}_{\mathrm{CM}},0)\big) \big] + C_{\mathrm{G}} \big( (1-\sqrt{1-S}) \rho \big) \\
        &= C_{\mathrm{ub}}(\tilde{\rho}_{\mathrm{CM}},0) + C_{\mathrm{G}} \big( (1-\sqrt{1-S}) \rho \big). \label{eq:ub_decomp}
    \end{align}
    Comparing \eqref{eq:ub_decomp} with \eqref{eq:sp_rate}, the upper bound takes the same form as the superposition rate, except that the constant-modulus capacity $C_{\mathrm{CM}}(\tilde{\rho}_{\mathrm{CM}}) = C(\tilde{\rho}_{\mathrm{CM}},0)$ is replaced with its upper bound $C_{\mathrm{ub}}(\tilde{\rho}_{\mathrm{CM}},0)$.
    Subtracting \eqref{eq:sp_rate} from \eqref{eq:ub_decomp} therefore gives
    \begin{equation}
        C_{\mathrm{ub}}(\rho,S) - C_{\mathrm{SP}}(\rho,S) = C_{\mathrm{ub}}(\tilde{\rho}_{\mathrm{CM}},0) - C(\tilde{\rho}_{\mathrm{CM}},0) = \Delta(\tilde{\rho}_{\mathrm{CM}}) \label{eq:gap_ub3}
    \end{equation}
    where the last equality holds by definition \eqref{eq:delta_def}.
    The lemma follows since $C(\rho,S) \leq C_{\mathrm{ub}}(\rho,S)$.
\end{proof}
Since Lemma~\ref{lemma:gap_upper_bound} holds for every $\rho$ and $S$, the worst-case gap can be bounded as
\begin{equation}
    \sup_{\rho \geq 0, \, S \in [0,1]} C(\rho,S) - C_{\mathrm{SP}}(\rho,S) \, \leq \; \sup_{\rho \geq 0} \, \Delta( \rho ). \label{eq:lemma_stage}
\end{equation}
Next, we show that \eqref{eq:gap_upper_bound} is tight at high SNR, so that \eqref{eq:lemma_stage} holds with equality.

\subsubsection{Asymptotic tightness}
Notice that the proof of Lemma~\ref{lemma:gap_upper_bound} utilizes only a single inequality, which is $C(\rho,S) \leq C_{\mathrm{ub}}(\rho,S)$.
Therefore, \eqref{eq:gap_upper_bound} is tight whenever $C_{\mathrm{ub}}$ is tight.
We now show that this is the case at high SNR, where the capacity upper bound $C_{\mathrm{ub}}$ \eqref{eq:upperbound} and lower bound $C_{\mathrm{lb}}$ \eqref{eq:lowerbound} coincide.
\begin{lemma}
    \label{lemma:highsnr}
    For every $S \in (0,1]$, the upper bound on the gap in \eqref{eq:gap_upper_bound} is attained at high SNR, i.e.,
    \begin{equation}
        \lim_{\rho \to \infty} \; C(\rho,S) - C_{\mathrm{SP}}(\rho,S) = \lim_{\rho \to \infty} \Delta \big( \tilde{\rho}_{\mathrm{CM}} (\rho,S) \big). \label{eq:highsnr_limit}
    \end{equation}
    Furthermore, the high-SNR limit of the slack is given by
    \begin{equation}
        \lim_{\rho \to \infty} \, \Delta \big( \tilde{\rho}_{\mathrm{CM}}(\rho,S) \big) = \Delta \bigg( \frac{ \sqrt{1-S} }{ 1 - \sqrt{1-S} } \bigg). \label{eq:limit_value}
    \end{equation}
\end{lemma}
\begin{proof}
    We start by subtracting $C_{\mathrm{SP}}$ from the chain of inequalities $C_{\mathrm{lb}} \leq C \leq C_{\mathrm{ub}}$ to get
    \begin{equation}
        C_{\mathrm{lb}}(\rho,S) - C_{\mathrm{SP}}(\rho,S)
        \leq
        C(\rho,S) - C_{\mathrm{SP}}(\rho,S)
        \leq
        C_{\mathrm{ub}}(\rho,S) - C_{\mathrm{SP}}(\rho,S). \label{eq:high_snr0}
    \end{equation}
    Adding and subtracting $C_{\mathrm{ub}}$ on the left-hand side and using \eqref{eq:gap_ub3}, we can re-write \eqref{eq:high_snr0} as
    \begin{equation}
        \Delta \big( \tilde{\rho}_{\mathrm{CM}}(\rho,S) \big) - \big[ C_{\mathrm{ub}}(\rho,S) - C_{\mathrm{lb}}(\rho,S) \big] \leq C(\rho,S) - C_{\mathrm{SP}}(\rho,S) \leq \Delta \big( \tilde{\rho}_{\mathrm{CM}}(\rho,S) \big). \label{eq:high_snr1}
    \end{equation}
    It remains to evaluate $C_{\mathrm{ub}} - C_{\mathrm{lb}}$ as $\rho \to \infty$.
    Using \eqref{eq:upperbound} and \eqref{eq:lowerbound}, we have
    \begin{equation}
        C_{\mathrm{ub}}(\rho,S) - C_{\mathrm{lb}}(\rho,S) = h_{\max} \big( \kappa_Y(\rho,S) \big) - \log \bigg( \frac{\pi e + e^{h_{\max}(1+S)} \rho}{1+\rho} \bigg). \label{eq:high_snr2}
    \end{equation}
    To evaluate the high-SNR limit of \eqref{eq:high_snr2}, we observe that the maximum output kurtosis \eqref{eq:output_kurtosis} converges to the maximum input kurtosis, i.e.,
    \begin{equation}
        \lim_{\rho \to \infty} \kappa_Y(\rho,S) = 1+S
    \end{equation}
    so that by the continuity of $h_{\max}$, we get
    \begin{equation}
        \lim_{\rho \to \infty} C_{\mathrm{ub}}(\rho,S) - C_{\mathrm{lb}}(\rho,S) = 0.
    \end{equation}
    Taking the limit in \eqref{eq:high_snr1} completes the proof of \eqref{eq:highsnr_limit}.

    Finally, to show that \eqref{eq:limit_value} holds, we note that the high-SNR limit of the effective SNR \eqref{eq:effective_snr} is
    \begin{equation}
        \lim_{\rho \to \infty} \tilde{\rho}_{\mathrm{CM}}(\rho,S) = \frac{\sqrt{1-S}}{1-\sqrt{1-S}} \label{eq:effective_snr_limit}
    \end{equation}
    and, by continuity, the slack $\Delta \big( \tilde{\rho}_{\mathrm{CM}}(\rho,S) \big)$ converges to $\Delta$ evaluated at \eqref{eq:effective_snr_limit}.
\end{proof}
Hence, for any given $S \in (0,1]$, the upper bound in \eqref{eq:gap_upper_bound} is attained at high SNR, where it equals \eqref{eq:limit_value}.
Therefore, we can lower-bound the worst-case gap as
\begin{equation}
    \sup_{\rho \geq 0, \, S \in [0,1]} C(\rho,S) - C_{\mathrm{SP}}(\rho,S) \geq \sup_{S \in (0,1]} \Delta \bigg( \frac{ \sqrt{1-S} }{ 1 - \sqrt{1-S} } \bigg) = \sup_{\rho \geq 0} \, \Delta(\rho)
\end{equation}
where the equality follows since \eqref{eq:effective_snr_limit} takes every value in $[0,\infty)$ as $S$ ranges over $(0,1]$.
Thus, we get the reverse inequality of \eqref{eq:lemma_stage}, which completes the proof of Theorem~\ref{theorem:main}.

\begin{figure}[t]
    \centering
    \includegraphics[width=0.7\linewidth]{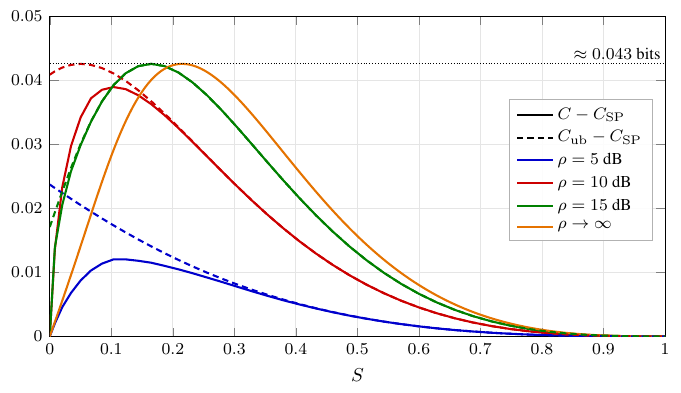}
    \caption{The capacity gap and its upper bound versus the ISL budget for different SNRs.}
    \label{fig:tightness}
\end{figure}
Fig.~\ref{fig:tightness} illustrates Lemmas~\ref{lemma:gap_upper_bound} and~\ref{lemma:highsnr} by plotting the gap $C - C_{\mathrm{SP}}$, its upper bound $C_{\mathrm{ub}} - C_{\mathrm{SP}}$ in \eqref{eq:gap_upper_bound}, and their common high-SNR limit.
The gap and its upper bound nearly coincide away from $S=0$, i.e., the capacity upper bound \eqref{eq:upperbound} is nearly tight in this regime.
As the SNR grows, both curves approach the high-SNR limit, which peaks at $S \approx 0.215$, i.e., the ISL budget for which the limit \eqref{eq:effective_snr_limit} equals the maximizer of $\Delta$.

\begin{remark}
    \label{remark:upperbound}
    As a byproduct of our results, we observe that the largest difference between the capacity upper bound \eqref{eq:upperbound} and the capacity admits the same characterization as in \eqref{eq:main}, given by
    \begin{equation}
        \sup_{\rho \geq 0, \, S \in [0,1]} C_{\mathrm{ub}}(\rho,S) - C(\rho,S) = \sup_{\rho \geq 0} \, \Delta(\rho) \approx 0.043 \text{ bits}.
    \end{equation}
    This follows since, using \eqref{eq:gap_ub3}, we have
    \begin{equation}
    C_{\mathrm{ub}}(\rho,S) - C(\rho,S) \leq C_{\mathrm{ub}}(\rho,S) - C_{\mathrm{SP}}(\rho,S) = \Delta \big( \tilde{\rho}_{\mathrm{CM}}(\rho,S) \big). \label{eq:slack_ub}
    \end{equation}
    At $S = 0$, the superposition scheme is capacity-achieving, i.e., $C_{\mathrm{SP}}(\rho,0) = C(\rho,0)$, and the effective SNR is $\tilde{\rho}_{\mathrm{CM}}(\rho,0) = \rho$.
    Hence, the inequality in \eqref{eq:slack_ub} holds with equality, and all three expressions equal $\Delta(\rho)$ by \eqref{eq:delta_def}, so that the largest difference is attained at $S = 0$.
\end{remark}

\subsection{Proof of Proposition~\ref{prop:delta_ub}}
\label{sec:proof_prop}
For each of the two functions in \eqref{eq:delta1} and \eqref{eq:delta2}, we show that it upper-bounds $\Delta$, that it is monotonic in the relevant range, and that it vanishes at the corresponding end, which together yield Proposition~\ref{prop:delta_ub}.

\subsubsection{Low-SNR bound (\ref{eq:delta1})}
Due to \eqref{eq:hmax_gaussian}, the term in brackets in \eqref{eq:delta} is non-negative, so that $\Delta(\rho) \leq \Delta_{\mathrm{ub}}^{(1)}(\rho)$ \eqref{eq:delta1}.
Moreover, $\Delta_{\mathrm{ub}}^{(1)}$ is non-decreasing as shown in Appendix~\ref{app:cm_loss}, and it vanishes as $\rho \to 0$ since $C_{\mathrm{G}}$ and $C_{\mathrm{CM}}$ are continuous and both vanish at $\rho = 0$.

\subsubsection{High-SNR bound (\ref{eq:delta2})}
Recall that the slack $\Delta$ \eqref{eq:delta_def} is defined as the difference between $C_{\mathrm{ub}}(\rho,0)$ and $C_{\mathrm{CM}}(\rho)$, neither of which is available in closed form.
We therefore obtain closed-form expressions that bound $C_{\mathrm{ub}}(\rho,0)$ from above and $C_{\mathrm{CM}}(\rho)$ from below, whose difference upper-bounds the slack $\Delta$.
For this difference to vanish as $\rho \to \infty$, both expressions must approach $C_{\mathrm{CM}}(\rho)$, since one lies above it and the other below it.
As we show next, the bounds we derive share the high-SNR asymptote of the constant-modulus capacity, which is given by $\frac{1}{2} \log ( \frac{4 \pi \rho}{e})$ \cite[eq.~(13)]{Wyner1966}, i.e.,
\begin{equation}
     \lim_{\rho \to \infty} \, C_{\mathrm{CM}}(\rho) - \frac{1}{2} \log \! \bigg( \frac{4 \pi \rho}{e} \bigg) = 0.
    \label{eq:cm_asymptote}
\end{equation}

\paragraph{Upper bound on $C_{\mathrm{ub}}(\rho,0)$}
\label{sec:hmax_upperbound}
Since $h_{\max}$ is the only term in \eqref{eq:upperbound} without a closed form, we bound it to obtain the following lemma.
\begin{lemma}
    \label{lemma:cub_upperbound}
    The capacity upper bound \eqref{eq:upperbound} at $S = 0$ is bounded above by
    \begin{equation}
        \label{eq:cub_ub}
        C_{\mathrm{ub}}(\rho,0) \leq \frac{1}{2} \log \! \bigg( \frac{4\pi\rho}{e} \bigg) + \frac{1}{2} \log \! \bigg( 1 + \frac{1}{2\rho} \bigg).
    \end{equation}
\end{lemma}
\begin{proof}
    We bound the differential entropy of any feasible $U$ in \eqref{eq:h_max} as
    \begin{align}
        h(U) 
        &= h \big( |U|,\angle U \big) + \E[\log|U|] \label{eq:polar1} \\
        &\leq h(|U|) + \log(2\pi) + \E[\log|U|] \label{eq:polar2} \\
        &= h(|U|^2) + \log \pi \label{eq:polar3}
    \end{align}
    where \eqref{eq:polar1} and \eqref{eq:polar2} follow as in \cite[eqs.~(6) and (12)]{Shamai1995}, and \eqref{eq:polar2} holds with equality when $U$ is circularly symmetric.
    The last equality \eqref{eq:polar3} holds since the density of $|U|^2$ can be written as $f_{|U|^2}(w^2) = f_{|U|}(w)/(2w)$ for $w \geq 0$, which yields
    \begin{equation}
        h(|U|^2) = h(|U|) + \E \big[\log (2|U|) \big].
    \end{equation}

    Since $U$ is feasible in \eqref{eq:h_max}, $|U|^2$ has unit mean and second moment at most $\kappa$, so that its variance
    \begin{equation}
        \mathrm{Var}(|U|^2) \triangleq \E[|U|^4] - \big( \E[|U|^2] \big)^2 \leq \kappa - 1.
    \end{equation}
    Since the Gaussian distribution maximizes differential entropy under a variance constraint \cite[Ex.~12.2.7]{Cover2006},
    \begin{equation}
        h(|U|^2) \leq \frac{1}{2} \log \! \big( 2 \pi e \, \mathrm{Var}(|U|^2) \big) \leq \frac{1}{2} \log \! \big( 2 \pi e (\kappa - 1) \big). \label{eq:diffent_power_bound}
    \end{equation}
    Plugging \eqref{eq:diffent_power_bound} into \eqref{eq:polar3} and taking the supremum yields
    \begin{equation}
        h_{\max}(\kappa) \leq \frac{1}{2} \log \! \big( 2 \pi^3 e (\kappa - 1) \big). \label{eq:feasible_bound}
    \end{equation}
    Substituting \eqref{eq:feasible_bound} in \eqref{eq:upperbound}, and using \eqref{eq:output_kurtosis}, we get an upper bound that is valid for every $\rho$ and $S$ given by
    \begin{equation}
        C_{\mathrm{ub}}(\rho,S) \leq \frac{1}{2} \log \! \bigg( \frac{2\pi}{e} \big( 1 + 2\rho + S\rho^2 \big) \bigg). \label{eq:ub_generic}
    \end{equation}
    Finally, setting $S=0$ in \eqref{eq:ub_generic} yields \eqref{eq:cub_ub}.
\end{proof}
\begin{remark}
    Although looser than $C_{\mathrm{ub}}$, the right-hand side of \eqref{eq:ub_generic} is a closed-form upper bound on the capacity.
    Combining it with $C(\rho,S) \leq C_{\mathrm{G}}(\rho)$, we get
    \begin{equation}
        C(\rho,S) \leq \min \! \bigg\{ C_{\mathrm{G}}(\rho), \ \frac{1}{2} \log \! \bigg( \frac{2\pi}{e} \big( 1 + 2\rho + S\rho^2 \big) \bigg) \bigg\} \label{eq:composite_bound}
    \end{equation}
    where the second term is smaller for $\kappa_Y(\rho,S) \leq 1 + e/(2\pi)$.
    This is similar in spirit to the composite capacity upper bounds in \cite[eq.~(1)]{McKellips2004} and \cite[eq.~(33)]{Thangaraj2017}.
    It equals $C_{\mathrm{G}}(\rho)$ at $S = 1$, and at $S = 0$, it is asymptotically tight at high SNR.
\end{remark}

\paragraph{Lower bound on $C_{\mathrm{CM}}(\rho)$}
\label{sec:cm_lowerbound}
Since the constant-modulus input carries information only in its phase, we discard the output amplitude and bound the mutual information between the input and output phases, which yields the following lemma.
\begin{lemma}
    \label{lemma:cm_lowerbound}
    The constant-modulus capacity \eqref{eq:cm_rate} is bounded below by
    \begin{equation}
        \label{eq:cm_lb}
        C_{\mathrm{CM}}(\rho) \geq \frac{1}{2} \log \! \bigg( \frac{4\pi\rho}{e} \bigg) - \frac{1}{2} \log \! \bigg( 1 + \frac{4}{\rho} + \pi^2 \rho \, e^{-\rho/4} \bigg).
    \end{equation}
\end{lemma}
\begin{proof}
    Recall the constant-modulus input $X_{\mathrm{CM}} = \sqrt{\rho} \, e^{\imag \Theta}$ with $\Theta \sim \mathcal{U}[-\pi,\pi)$ and its induced output $Y_{\mathrm{CM}} = X_{\mathrm{CM}} + Z$ where $Z \sim \CN(0,1)$.
    Let us denote the output phase as $\Phi \triangleq \angle Y_{\mathrm{CM}}$.
    Since $\Theta \to X_{\mathrm{CM}} \to Y_{\mathrm{CM}} \to \Phi$ form a Markov chain, we lower-bound $C_{\mathrm{CM}}(\rho) = I(X_{\mathrm{CM}};Y_{\mathrm{CM}})$ as 
    \begin{equation}
        C_{\mathrm{CM}}(\rho) \geq I(\Theta;\Phi) = \log(2\pi) - h(\Phi | \Theta) \label{eq:phase1}
    \end{equation}
    where the equality holds since $Y_{\mathrm{CM}}$ is circularly symmetric, i.e., $\Phi \sim \mathcal{U}[-\pi,\pi)$.

    It is now convenient to describe the relationship between the input and output phases through an additive phase error term.
    To this end, we re-write the input-output relationship such that
    \begin{equation}
        e^{\imag \Phi} |Y_{\mathrm{CM}}| = e^{\imag \Theta} \big( \sqrt{\rho} + e^{-\imag \Theta} Z \big) \label{eq:noise_sep}
    \end{equation}
    and define $\tilde{Z} \triangleq \sqrt{\rho} + e^{-\imag \Theta} Z$, whose argument $\Psi \triangleq \angle \tilde{Z}$ is the phase error.
    Note that since $Z \sim \CN(0,1)$ is circularly symmetric and independent of $\Theta$, we have $e^{-\imag \Theta} Z \sim \CN(0,1)$, and hence $\tilde{Z} \sim \CN(\sqrt{\rho},1)$.
    
    We continue by taking the argument of \eqref{eq:noise_sep}, which gives us
    \begin{equation}
        \Phi = \Theta + \Psi \qquad (\text{mod } 2\pi).
    \end{equation}
    Conditioned on $\Theta$, the output phase $\Phi$ is a shifted version of the phase error $\Psi$, so that we can write
    \begin{align}
        h(\Phi | \Theta) = h(\Psi | \Theta) \leq h(\Psi) \label{eq:diffent_angles}
    \end{align}
    where the inequality follows as conditioning reduces the differential entropy.
    Plugging \eqref{eq:diffent_angles} into \eqref{eq:phase1} further lower bounds $C_{\mathrm{CM}}$ such that
    \begin{equation}
        C_{\mathrm{CM}}(\rho) \geq \log(2\pi) - h(\Psi). \label{eq:phase2}
    \end{equation}
    As in \eqref{eq:diffent_power_bound}, the maximum-entropy property of the Gaussian distribution yields
    \begin{equation}
        h(\Psi) \leq \frac{1}{2} \log \! \big( 2 \pi e \, \mathrm{Var}(\Psi) \big) \leq \frac{1}{2} \log \! \big( 2 \pi e \, \E[\Psi^2] \big) \label{eq:variance_bound}
    \end{equation}
    where we utilize $\mathrm{Var}(\Psi) \triangleq \E[\Psi^2] - \E[\Psi]^2 \leq \E[\Psi^2]$.
    Plugging \eqref{eq:variance_bound} into \eqref{eq:phase2} gives us
    \begin{equation}
        C_{\mathrm{CM}}(\rho) \geq \frac{1}{2} \log \! \bigg( \frac{2\pi}{e} \bigg) - \frac{1}{2} \log \E[\Psi^2]. \label{eq:phase3}
    \end{equation}
    It remains to upper-bound the second moment of the phase error $\E[\Psi^2]$.
    To this end, we utilize
    \begin{equation}
        \E[\Psi^2] \leq \frac{1}{2\rho} \bigg( 1 + \frac{4}{\rho} + \pi^2 \rho \, e^{-\rho/4} \bigg) \label{eq:phase_bound}
    \end{equation}
    which is proved in Appendix~\ref{app:phase_error}.
    Finally, plugging \eqref{eq:phase_bound} into \eqref{eq:phase3} yields \eqref{eq:cm_lb}.
\end{proof}

\paragraph{Combining the bounds}
Subtracting \eqref{eq:cm_lb} from \eqref{eq:cub_ub}, the common asymptote \eqref{eq:cm_asymptote} cancels, which yields $\Delta(\rho) \leq \Delta_{\mathrm{ub}}^{(2)}(\rho)$ \eqref{eq:delta2}.
Moreover, the first term of $\Delta_{\mathrm{ub}}^{(2)}$ in \eqref{eq:delta2} is decreasing in $\rho$, and so is the second for $\rho \geq 4$, since the derivative of $\rho \, e^{-\rho/4}$ is $(1 - \rho/4) \, e^{-\rho/4} \leq 0$ in this range, and both terms vanish as $\rho \to \infty$, which completes the proof of Proposition~\ref{prop:delta_ub}.

\section{Conclusion}
\label{sec:conclusion}
We studied the capacity of the complex AWGN channel under second-moment and kurtosis constraints, which arises in OFDM-based ISAC systems when the normalized ISL is adopted as a sensing cost.
The capacity-achieving input is constant-modulus with uniform phase at the sensing-optimal endpoint, complex Gaussian at the communication-optimal endpoint, and is supported on finitely many concentric rings in between.
We proposed the superposition of the two endpoint inputs as a simple signaling scheme, tuned to the ISL budget through a single power-allocation parameter.

Our main result showed that the worst-case gap between the capacity and the superposition rate, over all SNRs and ISL budgets, is approximately $0.043$ bits.
To establish this, we showed that the maximum-entropy capacity upper bound decomposes like the superposition rate, so that their difference equals the slack of the upper bound on the constant-modulus capacity at a reduced SNR.
This slack upper-bounds the gap to the capacity, and the bound is asymptotically tight.
We further derived monotonic upper bounds on the slack, through which we showed that its evaluation can be restricted to a bounded interval.

A natural next step for our study is superposition-based constellation shaping, where a finite-cardinality constant-modulus component, such as PSK, is superimposed on a Gaussian-like component, such as probabilistically shaped QAM, with a power split tuned to the ISL budget.
Multiple-input multiple-output (MIMO) channels are another important extension, since there, the precoder governs how each direction is illuminated, and thus becomes an additional design variable.
Extending our analysis to frequency-selective channels is of both theoretical and practical relevance, since there, the power allocation across subcarriers and the input distribution compete for the ISL budget, giving rise to a form of the \emph{subspace trade-off} of \cite{Xiong2023} on top of the deterministic-random trade-off studied here.
The frequency-selective setting has been recently considered from a constellation-shaping perspective in \cite{Geiger2026b}, where the power allocation and finite constellations are jointly optimized.
An immediate candidate scheme suggested by our results is to superimpose a constant-modulus input with uniform power allocation and a Gaussian input with water-filling, i.e., the sensing- and communication-optimal signaling strategies, respectively.
\appendices

\section{Proof of Proposition~\ref{prop:coding}}
\label{app:coding}
We first provide a proof sketch for the achievability, which follows standard arguments, and then prove the converse in full, which requires handling codewords of different powers.

\subsection{Achievability}
\label{sec:achievability}
To prove achievability, it suffices to show that, for any $F_X$ satisfying the constraints in \eqref{eq:capacity}, there exists a sequence of codebooks satisfying \eqref{eq:power} and \eqref{eq:isl} with maximal decoding error probability $p_{\mathrm{e}} \to 0$ and rate $\tfrac{1}{KN} \log M \to I(X;Y)$.
Optimizing over $F_X$ then shows that all rates below $C(P,S)$ are achievable.

Following the proof techniques employed in \cite{Joudeh2023, Yilmaz2026a}, for a fixed $\delta > 0$, we draw all codewords from
\begin{equation}
    \bm{\mathcal{B}}_{\delta}(F_X) \triangleq \big\{ \bm{x} \in \mathbb{C}^{K \times N} : \; \big| \hat{\mu}_{\ell}(\bm{x}) - \E[|X|^{\ell}] \big| \leq \delta, \quad \ell = 2,4 \big\} \label{eq:codebook_set}
\end{equation}
which is a moment-constrained version of the \emph{almost-constant covariance codes} therein.
The empirical second moment of every codeword $\bm{x} \in \bm{\mathcal{B}}_{\delta}(F_X)$ is bounded as
\begin{equation}
    \hat{\mu}_2(\bm{x}) \leq \E[|X|^2] + \delta \leq P + \delta
\end{equation}
where the first inequality is due to \eqref{eq:codebook_set} and the second due to \eqref{eq:capacity}.
Regarding the ISL constraint, every codeword $\bm{x} \in \bm{\mathcal{B}}_{\delta}(F_X)$ satisfies
\begin{equation}
    \frac{\hat{\mu}_4(\bm{x})}{\big( \hat{\mu}_2(\bm{x}) \big)^2} -1 \leq \frac{\E[|X|^4] + \delta}{\big( \E[|X|^2] - \delta \big)^2} - 1 = \frac{\E[|X|^4]}{\big( \E[|X|^2] \big)^2}  - 1 + \delta' \leq S + \delta'
\end{equation}
where the first inequality holds since $\hat{\mu}_4(\bm{x}) \leq \E[|X|^4] + \delta$ and $\hat{\mu}_2(\bm{x}) \geq \E[|X|^2] - \delta$ by \eqref{eq:codebook_set}, the last inequality is due to \eqref{eq:capacity}, and $\delta' \to 0$ as $\delta \to 0$.
Hence, all codewords satisfy the power and ISL constraints up to a margin that vanishes as $\delta \to 0$.

It remains to show that there exists a sequence of codebooks whose codewords lie in $\bm{\mathcal{B}}_{\delta}(F_X)$ with $\frac{1}{KN} \log M \to I(X;Y)$ and $p_{\mathrm{e}} \to 0$.
To this end, we invoke the extended Feinstein's lemma \cite[Thm.~20.7]{Polyanskiy2025}, similar to \cite{Joudeh2023, Yilmaz2026a}, by noting that an input $\tilde{\bm{X}}$ with i.i.d.\ entries $\tilde{X}_{k,n} \sim F_X$ satisfies $\Prb\big[ \tilde{\bm{X}} \in \bm{\mathcal{B}}_{\delta}(F_X) \big] \to 1$ as $KN \to \infty$ by the weak law of large numbers.
The existence of such codebooks then follows as in \cite[Sec.~IV-A]{Joudeh2023}, \cite[Sec.~IV-B]{Yilmaz2026a}, which completes the proof of achievability.
\subsection{Converse}
\label{sec:converse}
For the converse, we show that every sequence of codebooks whose codewords satisfy \eqref{eq:power} and \eqref{eq:isl}, with maximal decoding error probability $p_{\mathrm{e}} \to 0$ and rate $\frac{1}{KN} \log M \to R$, must have $R \leq C(P,S)$.
The standard cost-constrained converse \cite{Joudeh2022, Joudeh2023, Yilmaz2026a, Yilmaz2026b} does not directly apply, since averaging codewords of different powers can increase the kurtosis.
We therefore partition the codebook into sub-codebooks of similar power, within each of which the averaged input nearly satisfies the kurtosis constraint.
This is analogous to the converse in \cite[Sec.~5.2]{Wu2024} for discrete memoryless channels, where the codebook is partitioned into constant-composition sub-codebooks to handle a non-convex constraint on the input type.

To this end, we fix $\delta > 0$ and partition $[0,P]$ into $KN$ power shells
\begin{equation}
    \mathcal{P}_1 \triangleq \big[ 0, \, P (1+\delta)^{1-KN} \big], \qquad \mathcal{P}_j \triangleq \big( P (1+\delta)^{j-KN-1}, \, P (1+\delta)^{j-KN} \big], \quad j=2,\dots,KN. \label{eq:shells}
\end{equation}
We observe that apart from the lowest shell $\mathcal{P}_1$, the power within each shell varies by at most a factor of $1+\delta$, which will be useful for our purpose.
The corresponding sub-codebooks are given by
\begin{equation}
    \bm{\mathcal{C}}_j \triangleq \big\{ \bm{x} \in \bm{\mathcal{C}} : \; \hat{\mu}_2(\bm{x}) \in \mathcal{P}_j \big\}, \quad j = 1,\dots,KN.
\end{equation}

Let $\bm{X} = \bm{x}(W)$ be the transmitted codeword whose $(k,n)$-th entry is $X_{k,n} = x_{k,n}(W)$, $\bm{Y}$ the corresponding channel output whose $(k,n)$-th entry is $Y_{k,n}$, and $J$ the index of the sub-codebook containing $\bm{X}$, i.e., $J = j$ if $\bm{X} \in \bm{\mathcal{C}}_j$.
Recall that the message $W$ is uniformly distributed over the message set $\mathcal{M}$.
By Fano's inequality \cite[Thm.~2.10.1]{Cover2006}, we have
\begin{equation}
    (1-p_{\mathrm{e}})\log M \leq I(\bm{X};\bm{Y}) + \log 2 \label{eq:fano}
\end{equation}
where we used that the maximal decoding error probability upper-bounds the average one.

Next, we bound $I(\bm{X};\bm{Y})$ by the mutual information within a single sub-codebook.
To this end, we reveal $J$ to the receiver as side information, which can only increase the mutual information, so that
\begin{align}
    I(\bm{X};\bm{Y})
    &\leq I(\bm{X};\bm{Y},J) \\
    &\leq I(\bm{X};\bm{Y} \mid J) + \log (KN) \label{eq:conv1} \\
    &= \sum_{j=1}^{KN} \Prb[J=j] \cdot I(\bm{X};\bm{Y} \mid J=j) + \log (KN) \label{eq:conv2}
\end{align}
where \eqref{eq:conv1} follows from the chain rule and $I(\bm{X};J) = H(J) \leq \log (KN)$ as $J$ is a function of $\bm{X}$.
From here on, we follow the standard converse within a sub-codebook $\bm{\mathcal{C}}_{j}$, and bound the conditional mutual information $I(\bm{X};\bm{Y} \mid J = j)$ for any $j$ with $\Prb[J=j] > 0$.
Since the channel is memoryless, we have
\begin{equation}
   I(\bm{X};\bm{Y} \mid J = j) \leq \sum_{k=0}^{K-1} \sum_{n=0}^{N-1} I( X_{k,n} ; Y_{k,n} \mid J = j ). \label{eq:conv3}
\end{equation}

Let $\bar{X}_j$ follow the averaged input distribution over $\bm{\mathcal{C}}_{j}$, with probability mass function (pmf)
\begin{equation}
    p_{\bar{X}_j}(x) \triangleq \frac{1}{KN} \sum_{k=0}^{K-1} \sum_{n=0}^{N-1} \Prb\big[ X_{k,n} = x \mid J = j \big]
\end{equation}
and let $\bar{Y}_j \triangleq \bar{X}_j + Z$ be the corresponding channel output.
Using Jensen's inequality and the concavity of mutual information in the input distribution, we further bound \eqref{eq:conv3} as
\begin{equation}
    I(\bm{X};\bm{Y} \mid J = j) \leq KN \cdot I( \bar{X}_j ; \bar{Y}_j ). \label{eq:conv4}
\end{equation}

It remains to bound $I(\bar{X}_j;\bar{Y}_j)$ through the moments of $\bar{X}_j$.
Since $W$ is uniform over the messages of $\bm{\mathcal{C}}_j$ given $J=j$, the second moment satisfies
\begin{equation}
    \E [|\bar{X}_j|^2] = \frac{1}{|\bm{\mathcal{C}}_{j}|} \sum_{\bm{x} \in \bm{\mathcal{C}}_{j}} \hat{\mu}_2(\bm{x}) \leq P(1+\delta)^{j-KN} \leq P.
\end{equation}
If $j \geq 2$, the kurtosis of $\bar{X}_j$ is further bounded as
\begin{align}
    \frac{\E[|\bar{X}_j|^4]}{\big( \E[|\bar{X}_j|^2] \big)^2}
    &= \frac{ \frac{1}{|\bm{\mathcal{C}}_j|} \sum_{\bm{x} \in \bm{\mathcal{C}}_j} \hat{\mu}_4(\bm{x}) }{ \big( \frac{1}{|\bm{\mathcal{C}}_j|} \sum_{\bm{x} \in \bm{\mathcal{C}}_j} \hat{\mu}_2(\bm{x}) \big)^2 } \\
    &\leq (1+S) \frac{ \frac{1}{|\bm{\mathcal{C}}_j|} \sum_{\bm{x} \in \bm{\mathcal{C}}_j} \hat{\mu}_2(\bm{x})^2 }{ \big( \frac{1}{|\bm{\mathcal{C}}_j|} \sum_{\bm{x} \in \bm{\mathcal{C}}_j} \hat{\mu}_2(\bm{x}) \big)^2 } \label{eq:conv5} \\
    &\leq (1+S)(1+\delta)^2 \label{eq:conv6}
\end{align}
where \eqref{eq:conv5} follows from \eqref{eq:isl}, and \eqref{eq:conv6} holds since $P(1+\delta)^{j-KN-1} < \hat{\mu}_2(\bm{x}) \leq P(1+\delta)^{j-KN}$ for every $\bm{x} \in \bm{\mathcal{C}}_{j}$.
Hence, $I(\bar{X}_j;\bar{Y}_j) \leq C(P,S_\delta)$ with $S_\delta \triangleq (1+S)(1+\delta)^2 - 1$.
If $j = 1$, the power ratio within $\mathcal{P}_1$ is unbounded, so we use the bounded second moment alone, which gives $I(\bar{X}_1;\bar{Y}_1) \leq C_{\mathrm{G}} (P(1+\delta)^{1-KN})$.

As a result, for any non-empty shell $j=1,\dots,KN$, we get
\begin{align}
    I(\bar{X}_j;\bar{Y}_j) 
    &\leq \max \! \big\{ C (P,S_{\delta} ), \, C_{\mathrm{G}} ( P(1+\delta)^{1-KN} ) \big\} \\
    &\leq C (P,S_{\delta} ) + C_{\mathrm{G}} ( P(1+\delta)^{1-KN} ) \label{eq:conv7} 
\end{align}
where \eqref{eq:conv7} follows since both terms are non-negative.
Combining \eqref{eq:conv7}, \eqref{eq:conv4}, and \eqref{eq:conv2}, we get
\begin{equation}
    I(\bm{X};\bm{Y}) \leq KN \cdot C (P,S_{\delta} ) + KN \cdot C_{\mathrm{G}} ( P(1+\delta)^{1-KN} ) + \log(KN). \label{eq:conv8}
\end{equation}
Finally, plugging \eqref{eq:conv8} into \eqref{eq:fano}, and normalizing by $KN$, we obtain
\begin{equation}
    (1-p_{\mathrm{e}}) \frac{1}{KN} \log M \leq C(P,S_\delta) + C_{\mathrm{G}} (P(1+\delta)^{1-KN}) + \frac{1}{KN} \log(2KN).
\end{equation}
Since $p_{\mathrm{e}} \to 0$ and $\frac{1}{KN} \log M \to R$, while $C_{\mathrm{G}}(P(1+\delta)^{1-KN}) \to 0$ and $\frac{1}{KN} \log(2KN) \to 0$, taking $KN \to \infty$ yields
\begin{equation}
    R \leq C(P, S_{\delta}).
\end{equation}
Since this holds for every $\delta > 0$, letting $\delta \to 0$ gives $R \leq C(P,S)$ by the continuity of $C(P,S)$ in $S$.

It remains to show this continuity, which we present next for completeness.
In particular, continuity on the interior of the domain follows from the concavity of $C(P,S)$ in $S$ for any fixed $P$, similar to \cite[Prop.~20.4]{Polyanskiy2025}. 
To see this, let $F_1$ and $F_2$ be optimal input distributions achieving $C(P,S_1)$ and $C(P,S_2)$, respectively, and let $t \in [0,1]$.
By the concavity of mutual information in the input distribution, we have
\begin{equation}
    t \, C(P,S_1) + (1-t) \, C(P,S_2) \leq I ( t F_1 + (1-t) F_2 ).
\end{equation}
Both $F_1$ and $F_2$ have second moment $P$ by \eqref{eq:input_set}, and the moment constraints are linear in the input distribution.
Thus, $t F_1 + (1-t) F_2$ has second moment $P$ and fourth moment at most $(1 + t S_1 + (1-t) S_2) P^2$, i.e., it belongs to $\mathcal{F}_X(P, t S_1 + (1-t) S_2)$.
Therefore, the right-hand side is further upper-bounded by $C(P, t S_1 + (1-t) S_2)$, which proves concavity and completes the proof of the converse.

\section{Proof of Proposition~\ref{prop:discrete_amplitude}}
\label{app:discrete_amplitude}
We now prove that the amplitude of the capacity-achieving input has finitely many mass points for $0 < S < 1$.
To this end, we introduce some preliminaries, then follow in the footsteps of \cite[Thm.~1]{Gursoy2005}: we first prove that the support is bounded, and then proceed to show that it is finite.

\subsection{Preliminaries}
For ease of exposition, we define the output power $V \triangleq |Y|^2$ and the input amplitude $A \triangleq |X|$.
We restrict our attention to circularly symmetric input-output pairs $X$ and $Y$ without loss of optimality.

The output power conditioned on the input amplitude has density \cite[eq.~(18)]{Shamai1995}
\begin{equation}
    f_{V|A}(v|a) = \exp ( - v - a^2 ) \, I_0 \big( 2 a \sqrt{v} \big).
\end{equation}
We denote the marginal density of the output power induced by an input amplitude with cdf $F_A$ as
\begin{equation}
    f_V(v ; F_A) \triangleq \int_0^{\infty} f_{V|A}(v|a) \, dF_A(a). \label{eq:marginalV}
\end{equation}
Similarly, we define the marginal entropy \cite{Shamai1995} (or entropy density \cite{Smith1971}) of $V$ as
\begin{equation}
    \hbar(a; F_A) \triangleq - \int_0^{\infty} f_{V|A}(v|a) \, \log f_V(v;F_A) \, dv. \label{eq:marginal_entropy}
\end{equation}
It is useful to note that the differential entropy of $V$ is simply the expectation of the marginal entropy with respect to the input amplitude such that
\begin{equation}
    h(V;F_A) = \int_0^{\infty} \hbar(a;F_A) \, dF_A(a).
\end{equation}

An alternative representation of the capacity \eqref{eq:capacity} adapted to our setup is given by \cite[eq.~(20)]{Shamai1995}
\begin{equation}
\label{eq:polar_capacity}
\begin{aligned}
    C(\rho,S) = \sup_{ F_A } &  \ h(V;F_A) - \log e
    \\ 
    \mathrm{s.t.} & \ \E [ A^2 ] = \rho
    \\ & \ \E[A^4] \leq (1+S) \rho^2
\end{aligned}
\end{equation}
where $F_A$ ranges over the distributions on $[0, \infty)$.
Let us denote the capacity-achieving input amplitude distribution as $F_0$ and its support set as $\mathcal{E}_0$.
Since $h(V;F_A)$ is concave in $F_A$ and the constraints in \eqref{eq:polar_capacity} are linear, the Kuhn--Tucker conditions, adapted from \cite[Prop.~2]{Gursoy2005} to our setting, state that $F_0$ is optimal iff there exist $\nu_2 \in \mathbb{R}$ and $\nu_4 \geq 0$ such that
\begin{equation}
    \hbar(a;F_0) \leq h(V;F_0) + \nu_2 \big( a^2 - \rho \big) + \nu_4 \big( a^4 - (1+S)\rho^2 \big) \label{eq:kkt}
\end{equation} 
for all $a \geq 0$, with equality if $a \in \mathcal{E}_0$.
We are now ready to prove that the optimal input must have a bounded amplitude.

\subsection{Proof of boundedness}
Since $0 < S < 1$, we have $\nu_4 > 0$.
Otherwise, \eqref{eq:kkt} would reduce to the optimality condition under the power constraint alone, so that $F_0$ would be the Rayleigh amplitude of the Gaussian input, which is not feasible as its fourth moment $2\rho^2$ exceeds $(1+S)\rho^2$.
Hence, the right-hand side of \eqref{eq:kkt} grows as $a^4$, and it remains to show the left-hand side grows at most as $a^2$.

We start by lower-bounding the marginal density of $V$ \eqref{eq:marginalV}.
Using the trivial bound $I_0(x) \geq 1$ which holds for all $x \geq 0$, we write
\begin{align}
    f_V(v; F_0) 
    &\geq \int_0^{\infty} \exp \! \big( \! - v - a^2 \big) \, dF_0(a) \\
    &\geq \exp \! \bigg( \!\! -v - \int_0^{\infty} a^2 \, dF_0(a) \bigg) \label{eq:entropy_dens_jensen} \\
    &= \exp ( - v - \rho ) \label{eq:ineq_marg}
\end{align}
where \eqref{eq:entropy_dens_jensen} follows from the convexity of the exponential function and Jensen's inequality.
Next, we upper-bound the marginal entropy of $V$ \eqref{eq:marginal_entropy} using \eqref{eq:ineq_marg} such that
\begin{align}
    \hbar(a;F_0) 
    &\leq \int_0^{\infty} f_{V | A}(v | a) \, \big( v + \rho \big) \, dv \\
    &= \E[V | A=a] + \rho \\
    &= a^2 + 1 + \rho. \label{eq:final_ent_ineq}
\end{align}
Hence, the marginal entropy grows at most as $a^2$, whereas the right-hand side of \eqref{eq:kkt} grows as $a^4$. 
Therefore, there exists a finite $\bar{a}$ such that \eqref{eq:kkt} holds with strict inequality for all $a > \bar{a}$, i.e., $\mathcal{E}_0 \subseteq [0,\bar{a}]$.

\subsection{Proof of finiteness}
Given boundedness, finiteness follows by contradiction as in \cite{Smith1971, Gursoy2005, Shamai1995}.
Suppose that $\mathcal{E}_0$ is infinite. 
Since $\mathcal{E}_0 \subseteq [0,\bar{a}]$, it has an accumulation point $a^{\star} \in [0,\bar{a}]$ by the Bolzano--Weierstrass theorem.
Define
\begin{equation}
    g(a) \triangleq \hbar(a;F_0) - h(V;F_0) - \nu_2 \big( a^2 - \rho \big) - \nu_4 \big( a^4 - (1+S) \rho^2 \big).
\end{equation}
Recall that, due to \eqref{eq:kkt}, we must have $g(a)=0$ for every $a \in \mathcal{E}_0$.
Moreover, $g$ extends to an analytic function on $\mathbb{C}$, as in \cite[App.~I]{Shamai1995}.
Since $g$ vanishes on $\mathcal{E}_0$, whose points accumulate at $a^{\star}$, the identity theorem yields $g = 0$ on $\mathbb{C}$.
That is, \eqref{eq:kkt} holds with equality for all $a \geq 0$, which contradicts the strict inequality established for $a > \bar{a}$ in the proof of boundedness.
Therefore, $\mathcal{E}_0$ is finite, i.e., $F_0$ is discrete with finitely many mass points.

\section{Numerical Method to Compute the Capacity}
\label{app:optimization}
The capacity in \eqref{eq:capacity} can be computed numerically through a convex program, which we summarize here.
We restrict our attention to circularly symmetric input-output pairs $X$ and $Y$ without loss of optimality, and denote the output amplitude as $\Omega \triangleq |Y|$.
Then, combining $I(X;Y) = h(Y) - \log(\pi e)$ and \eqref{eq:polar2} with equality for the circularly symmetric output $Y$, we can write
\begin{equation}
    I(X;Y) = h(\Omega) + \E[\log \Omega] + \log(2/e). \label{eq:mi}
\end{equation}
Given $A = a$, the output amplitude $\Omega$ follows a Rician distribution with density
\begin{equation}
    f_{\Omega|A}(\omega|a) = 2 \omega \, \exp \big( \! - \! (\omega^2 + a^2) \big) \, I_0 ( 2 a \omega ). \label{eq:channel_law}
\end{equation}
We select $N_a = 100$ and $N_{\omega} = 10000$ uniformly spaced input and output amplitude points, respectively, which are given by
\begin{equation}
    a_i \triangleq \frac{i-1}{N_a-1} \, a_{\max} \quad \text{and} \quad \omega_j \triangleq \frac{j-1}{N_{\omega}-1} \, \omega_{\max}
\end{equation}
where we further select the boundaries as $a_{\max} = 4 \sqrt{\rho}$ and $\omega_{\max} = a_{\max} + 8$.
We denote the pmf of the input amplitude by $p_A(a_i) \triangleq \Prb[A=a_i]$, and define the conditional pmf of the output amplitude $\Omega$ given the input amplitude $A$ as
\begin{equation}
    p_{\Omega|A}(\omega_j | a_i) \triangleq \frac{ f_{\Omega|A}(\omega_j|a_i)}{\sum_{k=1}^{N_{\omega}} f_{\Omega|A}(\omega_k|a_i) }
\end{equation} 
where the normalization is to ensure that we get a valid conditional pmf while discretizing the output amplitude space.
Hence, the pmf of the output amplitude induced by an input amplitude pmf $p_A$ is
\begin{equation}
    p_{\Omega}(\omega_j;p_A) = \sum_{i=1}^{N_a} p_A(a_i) \, p_{\Omega|A}(\omega_j | a_i).
\end{equation}
Finally, denoting the resolution of the resulting output amplitude grid as $\delta_\omega \triangleq \omega_{\max}/(N_{\omega}-1)$ and using \eqref{eq:mi}, the capacity is approximated by the concave optimization problem
\begin{align}
    C(\rho,S) \approx & \max_{p_A} \;
    \sum_{j=1}^{N_{\omega}} p_{\Omega}(\omega_j;p_A) \log \! \bigg( \frac{\omega_j}{p_{\Omega}(\omega_j;p_A)} \bigg)
    + \log \! \big( 2 \delta_\omega / e \big) \notag \\
    & \text{s.t.} \quad
     p_A(a_i) \geq 0,
    \quad \sum_{i=1}^{N_a} p_A(a_i) = 1, \label{eq:opt} \\
    & \sum_{i=1}^{N_a} a_i^2\, p_A(a_i) = \rho,
    \quad  \sum_{i=1}^{N_a} a_i^4\, p_A(a_i) \leq (1+S)\,\rho^2. \notag
\end{align}

\section{Maximum Entropy Function}
\label{app:max_entropy}
Here, we evaluate the parameters $\alpha$, $\beta$, and $\gamma$ of the maximum-entropy density \eqref{eq:maxent_pdf}, show that this density exists for every $\kappa \in (1,2)$, and establish the continuity of $h_{\max}$ on this interval.

Using \cite[Thm.~12.1.1]{Cover2006}, if a member of \eqref{eq:maxent_pdf} satisfies $\E[|U|^2] = 1$ and $\E[|U|^4] = \kappa$, it is the unique maximizer in \eqref{eq:h_max}, where the inequality in the fourth-moment constraint does not change the maximizer since $\beta > 0$.
The maximum differential entropy is then given by
\begin{equation}
    h_{\max}(\kappa) = \log \gamma + \alpha + \beta \kappa.
    \label{eq:max_diffent}
\end{equation}

\subsection{Parameters of the maximum-entropy density}
We start with the normalization constant $\gamma$, which ensures that \eqref{eq:maxent_pdf} integrates to one.
Let $\varphi(x) \triangleq \frac{1}{\sqrt{2\pi}} e^{-x^2/2}$ and $Q(x) \triangleq \int_x^{\infty} \varphi(t)\, dt$ denote the standard Gaussian pdf and its tail probability, respectively.
Since $f_U$ in \eqref{eq:maxent_pdf} depends only on $|u|$, we evaluate $\gamma$ in polar coordinates with $r \triangleq |u|$ and $\phi \triangleq \angle u$ as
\begin{align}
    \gamma(\alpha,\beta)
    &= \int_{-\pi}^{\pi} \int_{0}^{\infty} \exp \! \big( -\alpha r^2 - \beta r^4 \big) \, r \, dr \, d\phi \\
    &= \pi \int_0^{\infty} \exp \! \big( -\alpha t - \beta t^2 \big) \, dt \label{eq:gamma1} \\
    &= \pi \, \exp \! \bigg( \frac{\alpha^2}{4 \beta} \bigg) \int_0^{\infty} \exp \! \bigg( - \frac{1}{2} \bigg( \! \sqrt{2\beta} \, t + \frac{\alpha}{\sqrt{2 \beta}} \bigg)^2 \bigg) \, dt \label{eq:gamma2} \\
    &= \frac{\pi}{\sqrt{2\beta}} \, \exp \! \bigg( \frac{\alpha^2}{4 \beta} \bigg) \int_{\alpha/\sqrt{2\beta}}^{\infty} \exp(-s^2/2) \, ds \label{eq:gamma3} \\
    &= \frac{\pi}{\sqrt{2\beta}} \, \frac{Q \big(\alpha/\sqrt{2\beta} \big)}{ \varphi \big( \alpha/\sqrt{2\beta} \big) }. \label{eq:scaling}
\end{align}
Here, \eqref{eq:gamma1} follows by integrating over $\phi$ and substituting $t = r^2$, \eqref{eq:gamma2} by completing the square in the exponent, \eqref{eq:gamma3} by substituting $s = \sqrt{2\beta} \, t + \alpha/\sqrt{2\beta}$, and \eqref{eq:scaling} since $\int_x^{\infty} e^{-s^2/2} \, ds = \sqrt{2\pi} \, Q(x)$ and $\sqrt{2\pi} \, e^{x^2/2} = 1/\varphi(x)$.

Next, we show how to find $\alpha$ and $\beta$ that satisfy the moment constraints in \eqref{eq:h_max} by exploiting the coupling between them \cite[App.~B]{Geiger2026}.
By the same change of variable as in \eqref{eq:gamma1}, the pdf of $|U|^2$ is
\begin{equation}
    f_{|U|^2}(t) = \frac{\pi}{\gamma(\alpha,\beta)} \exp \! \big( -\alpha t - \beta t^2 \big) \label{eq:u_power}
\end{equation}
which satisfies the identity
\begin{equation}
    \frac{d}{dt} f_{|U|^2}(t) = -(\alpha + 2\beta t) \, f_{|U|^2}(t). \label{eq:derivative}
\end{equation}
Integrating \eqref{eq:derivative} over $t \geq 0$ and using \eqref{eq:u_power} gives
\begin{equation}
    \E\big[ \alpha + 2\beta |U|^2 \big] 
    = - \int_0^{\infty} d f_{|U|^2}(t) 
    = - f_{|U|^2}(t) \Big|_0^{\infty} 
    = \frac{\pi}{\gamma(\alpha,\beta)} \label{eq:moment1}
\end{equation}
where $f_{|U|^2}(t) \to 0$ as $t \to \infty$.
Similarly, multiplying \eqref{eq:derivative} by $t$ and integrating by parts over $t \geq 0$ yields
\begin{equation}
    \E\big[ \alpha |U|^2 + 2\beta |U|^4 \big] 
    = - \int_0^{\infty} t \, d f_{|U|^2}(t)
    = -  t \, f_{|U|^2}(t) \Big|_0^{\infty} + \int_0^{\infty} f_{|U|^2}(t) \, dt
    = 1. \label{eq:moment2}
\end{equation}

We now restrict \eqref{eq:maxent_pdf} to unit power and denote its fourth moment by $\kappa_U$.
Substituting $\E[|U|^2] = 1$ and $\E[|U|^4] = \kappa_U$ in \eqref{eq:moment1} and \eqref{eq:moment2}, we obtain
\begin{align}
    \alpha + 2\beta &= \frac{\pi}{\gamma(\alpha,\beta)}, \label{eq:moment_eq1} \\
    \alpha + 2\beta \kappa_U &= 1. \label{eq:moment_eq2}
\end{align}
Let $\eta \triangleq \alpha/\sqrt{2\beta}$ and $\xi(\eta) \triangleq \varphi(\eta)/Q(\eta) > 0$, the ratio of the standard Gaussian pdf to its tail probability.
Combining \eqref{eq:moment_eq1} with \eqref{eq:scaling} gives $\sqrt{2 \beta} = \xi(\eta) - \eta$, so that all parameters are functions of $\eta$ only:
\begin{equation}
    \alpha = \eta \big( \xi(\eta) - \eta \big), \qquad \beta = \frac{1}{2} \big( \xi(\eta) - \eta \big)^2, \qquad \gamma = \frac{\pi}{\xi(\eta) \big( \xi(\eta) - \eta \big)} \label{eq:params_eta}
\end{equation}
where $\xi(\eta) - \eta > 0$ for all $\eta$ \cite[eq.~(1)]{Thangaraj2017}.
Solving \eqref{eq:moment_eq2} for $\kappa_U$ and using \eqref{eq:params_eta}, the kurtosis is given by
\begin{equation}
    \kappa_U(\eta) = \frac{1 - \alpha}{2\beta} = \frac{1 - \eta \big( \xi(\eta) - \eta \big)}{\big( \xi(\eta) - \eta \big)^2}. \label{eq:kurtosis_mapping}
\end{equation}
That is, every $\eta$ yields a unit-power member of \eqref{eq:maxent_pdf} with kurtosis $\kappa_U(\eta)$, which is therefore the maximizer in \eqref{eq:h_max} for $\kappa = \kappa_U(\eta)$.
Using \eqref{eq:max_diffent} and \eqref{eq:params_eta}, the resulting maximum differential entropy is given by
\begin{equation}
    h_{\max}\big( \kappa_U(\eta) \big)
    = \log \pi + \frac{1}{2} \Big[ 1 + \eta \big( \xi(\eta) - \eta \big) \Big] - \log \! \Big[ \xi(\eta) \big( \xi(\eta) - \eta \big) \Big]. \label{eq:hmax_eta}
\end{equation}
Thus, $h_{\max}(\kappa)$ is evaluated by solving $\kappa_U(\eta) = \kappa$ for $\eta$ numerically and substituting the solution in \eqref{eq:hmax_eta}.

\subsection{Existence and continuity}
It remains to show that every $\kappa \in (1,2)$ satisfies $\kappa = \kappa_U(\eta)$ for some $\eta$, so that the maximizer in \eqref{eq:h_max} exists.
Since $\kappa_U$ \eqref{eq:kurtosis_mapping} is continuous, by the intermediate value theorem, it suffices to show that $\kappa_U \to 1$ as $\eta \to -\infty$ and $\kappa_U \to 2$ as $\eta \to \infty$.

For $\eta \leq 0$, we can write \eqref{eq:kurtosis_mapping} as
\begin{equation}
    \kappa_U(\eta) - 1 = \frac{1 + \eta \, \xi(\eta) - \xi(\eta)^2}{\big( \xi(\eta) - \eta \big)^2} \leq \frac{1}{\eta^2}
\end{equation}
since $\xi(\eta) > 0$, so that the numerator is at most one and the denominator is at least $\eta^2$, and hence $\kappa_U(\eta) \to 1$ as $\eta \to -\infty$.
For $\eta > 0$, since scaling $U$ changes $\alpha$ and $\beta$ but not $\eta$ or the kurtosis, we may fix $\alpha = 1$, so that $\beta = 1/(2\eta^2)$.
As $\eta \to \infty$, we have $\beta \to 0$, and the pdf of $|U|^2$ in \eqref{eq:u_power} tends to $e^{-t}$, i.e., $U$ tends to $\CN(0,1)$, whose kurtosis is two.

Moreover, $\kappa_U$ is one-to-one since the maximizing density in \eqref{eq:h_max} is unique.
Being continuous and one-to-one, $\kappa_U$ increases strictly from $1$ to $2$, so its inverse is continuous on $(1,2)$.
Hence, by \eqref{eq:hmax_eta}, $h_{\max}(\kappa)$ is a continuous function of $\eta = \kappa_U^{-1}(\kappa)$, and is therefore continuous on $(1,2)$.

\section{Monotonicity of the Constant-Modulus Rate Loss}
\label{app:cm_loss}
In this part, we show that the rate loss of constant-modulus signaling compared to Gaussian signaling is non-decreasing in the SNR.
To this end, we show that the first derivative of $C_\mathrm{G}(\rho) - C_{\mathrm{CM}}(\rho)$ is non-negative.
The derivative of the Gaussian capacity is readily calculated as $\frac{d}{d\rho} C_{\mathrm{G}}(\rho) = \frac{1}{1+\rho}$.
Since $C_{\mathrm{CM}}(\rho)$ is not available in closed form, we utilize the I-MMSE relationship for complex channels \cite[Sec.~V-D]{Guo2005}.
Specifically, we set $U \triangleq e^{\imag \Theta}$ with $\Theta \sim \mathcal{U}[-\pi,\pi)$ and $Y = \sqrt{\rho} \, U + Z$ with $Z \sim \CN(0,1)$, and we define
\begin{equation}
    \mathrm{mmse}_{\mathrm{CM}}(\rho) \triangleq \E \big[ | U - \E[ U \mid Y] |^2 \big]
\end{equation}
where $\E[U \mid Y]$ denotes the MMSE estimator of $U$.
Then, using the I-MMSE relationship, we have
\begin{equation}
    \frac{d}{d\rho} C_{\mathrm{CM}}(\rho) = \mathrm{mmse}_{\mathrm{CM}}(\rho).
\end{equation}
Since $U$ has unit power, the sub-optimal linear MMSE estimator $\frac{\sqrt{\rho}}{1+\rho} Y$ achieves a mean-squared error of $\frac{1}{1+\rho}$, which is equal to the MMSE of estimating the Gaussian input \cite[Sec.~II-D]{Guo2005}. 
Therefore, we get
\begin{equation}
    \frac{d}{d\rho} \big[ C_{\mathrm{G}}(\rho) - C_{\mathrm{CM}}(\rho) \big] = \frac{1}{1+\rho} - \mathrm{mmse}_{\mathrm{CM}}(\rho) \geq 0
\end{equation}
which completes the proof.

\section{Proof of the Phase Error Bound (\ref{eq:phase_bound})}
\label{app:phase_error}
We now prove the upper bound \eqref{eq:phase_bound} on the second moment of the phase error.
Recall that $\tilde{Z} \sim \CN(\sqrt{\rho},1)$, so that $\Re\{ \tilde{Z} \} \sim \mathcal{N}(\sqrt{\rho},1/2)$, $\Im \{ \tilde{Z} \} \sim \mathcal{N}(0,1/2)$, and that they are independent.

Consider the resulting phase error $\Psi = \angle \tilde{Z}$.
For $\Re \{ \tilde{Z} \} > 0$, it can be expressed as
\begin{equation}
    \Psi = \arctan \! \bigg( \frac{\Im\{ \tilde{Z} \}}{ \Re \{ \tilde{Z} \} } \bigg). \label{eq:arctan}
\end{equation}
In contrast, for $\Re \{ \tilde{Z} \} \leq 0$, \eqref{eq:arctan} does not hold since $\arctan(\cdot)$ takes values in $(-\pi/2,\pi/2)$.
We therefore split the expectation at a positive threshold, selected as $\sqrt{\rho}/2$, such that
\begin{equation}
    \E \big[ \Psi^2 \big] = \E \big[\Psi^2 \cdot \mathbbmss{1}\{ \Re \{ \tilde{Z} \} \leq \sqrt{\rho}/2 \} \big] 
    +
    \E \big[\Psi^2 \cdot \mathbbmss{1}\{ \Re \{ \tilde{Z} \} > \sqrt{\rho}/2 \} \big].
    \label{eq:cond_expec}
\end{equation}

Notice that we have $\Psi^2 \leq \pi^2$, which holds trivially since $\Psi \in [-\pi,\pi)$.
Therefore, the first term in \eqref{eq:cond_expec} is bounded as
\begin{align}
    \E \big[\Psi^2 \cdot \mathbbmss{1}\{ \Re \{ \tilde{Z} \} \leq \sqrt{\rho}/2 \} \big] 
    &\leq \pi^2 \, \Prb \big[ \Re \{ \tilde{Z} \} \leq \sqrt{\rho}/2 \big] \\
    &= \pi^2 \, Q \big(\sqrt{\rho/2} \, \big) \\
    &\leq \frac{\pi^2}{2} e^{-\rho/4}
    \label{eq:lefthalf_expec}
\end{align}
where \eqref{eq:lefthalf_expec} holds since we have $Q(x) \leq \frac{1}{2} e^{-x^2/2}$ for all $x \geq 0$.
For the second term in \eqref{eq:cond_expec}, the arctangent formula \eqref{eq:arctan} holds, and further using $|\arctan(t)| \leq |t|$ gives
\begin{align}
    \E \big[\Psi^2 \cdot \mathbbmss{1}\{ \Re \{ \tilde{Z} \} > \sqrt{\rho}/2 \} \big]
    &\leq \E \bigg[ \frac{
    \Im\{ \tilde{Z} \}^2
    }{
    \Re\{ \tilde{Z} \}^2
    } 
    \cdot \mathbbmss{1}\{ \Re \{ \tilde{Z} \} > \sqrt{\rho}/2 \} \bigg] \\
    &= \E \big[ \Im \{ \tilde{Z} \}^2 \big] \cdot \E \bigg[ \frac{ \mathbbmss{1}\{ \Re \{ \tilde{Z} \} > \sqrt{\rho}/2 \} }{ \Re \{ \tilde{Z} \}^2 } \bigg] \label{eq:indep} \\
    &= \frac{1}{2} \E \bigg[ \frac{ \mathbbmss{1}\{ \Re \{ \tilde{Z} \} > \sqrt{\rho}/2 \} }{ \Re \{ \tilde{Z} \}^2 } \bigg] \label{eq:inter_final}
\end{align}
where \eqref{eq:indep} follows from the independence of the real and imaginary parts, and \eqref{eq:inter_final} since $\Im \{ \tilde{Z} \} \sim \mathcal{N}(0,1/2)$.
Writing $\Re\{ \tilde{Z} \} = \sqrt{\rho} \, (1 + \Gamma)$ with $\Gamma \sim \mathcal{N}\big( 0,1/(2\rho) \big)$, from \eqref{eq:inter_final} we get
\begin{equation}
    \E \big[\Psi^2 \cdot \mathbbmss{1}\{ \Re \{ \tilde{Z} \} > \sqrt{\rho}/2 \} \big]
    \leq \frac{1}{2\rho} \, \E \bigg[ 
    \frac{
    \mathbbmss{1} \{ \Gamma > -1/2 \}
    }{
    (1+\Gamma)^2
    }
    \bigg]. \label{eq:interm_phase}
\end{equation}
To bound the right-hand side through the first two moments of $\Gamma$, we use the polynomial bound
\begin{equation}
    \frac{1}{(1+t)^2} \leq 1 - 2t + 8t^2 \quad \text{for } \; t \geq - \frac{1}{2} \label{eq:polynomial_bound}
\end{equation}
which is equivalent to $(1+t)^2 ( 1 - 2t + 8 t^2 ) - 1 = t^2(4t+5)(2t+1) \geq 0$ for $t \geq -1/2$.
Combining \eqref{eq:interm_phase} and \eqref{eq:polynomial_bound}, and dropping the indicator, which can only increase the expectation since $1 - 2t + 8t^2 > 0$ for all $t$, we get
\begin{equation}
    \E\big[\Psi^2 \cdot \mathbbmss{1}\{ \Re \{ \tilde{Z} \} > \sqrt{\rho}/2 \} \big]
    \leq \frac{1}{2 \rho} \, \E \big[ 1 - 2\Gamma + 8 \Gamma^2 \big]
    = \frac{1}{2 \rho} \bigg( 1 + \frac{4}{\rho} \bigg). \label{eq:final_phase_bound}
\end{equation}
Substituting \eqref{eq:lefthalf_expec} and \eqref{eq:final_phase_bound} into \eqref{eq:cond_expec} yields \eqref{eq:phase_bound}, which completes the proof.

\section*{Acknowledgment}
The authors used Anthropic's Claude (Fable 5.1) to explore proof strategies for the asymptotically tight lower bound on the constant-modulus capacity in Lemma~\ref{lemma:cm_lowerbound}, and to assist with editing and polishing the manuscript. 
The authors independently verified all mathematical statements, proofs, and references and take full responsibility for the contents.

\bibliographystyle{IEEEtran}
\bibliography{bibliography}
\end{document}